\documentclass[aip,pof,preprint,superscriptaddress]{revtex4-2}

\usepackage[T1]{fontenc}
\usepackage[utf8]{inputenc}
\usepackage{amsmath,amssymb,bm}
\usepackage{graphicx}
\usepackage{booktabs}
\usepackage{placeins}
\usepackage{hyperref}
\usepackage{xcolor}

\hypersetup{
    colorlinks=true,
    linkcolor=blue,
    citecolor=blue,
    urlcolor=blue
}

\newcommand{\dd}{\mathrm d}
\newcommand{\ii}{\mathrm i}
\newcommand{\kb}{k_{\mathrm B}}
\newcommand{\Tr}{\operatorname{Tr}}

\newcommand{\grad}{\boldsymbol\nabla}

\begin{document}

\title{From ionic correlations to concentrated-solution rheology: A Rayleighian theory of electrolyte viscosity}

\author{Yan A. Maliavko}
\affiliation{School of Applied Mathematics, HSE University, Tallinskaya st. 34, 123458 Moscow, Russia}

\author{Nikolai N. Kalikin}
\affiliation{Laboratory of Computational Physics, HSE University, Tallinskaya st. 34, 123458 Moscow, Russia}
\affiliation{Laboratory of Multiscale Modeling of Molecular Systems, G.A. Krestov Institute of Solution Chemistry of the Russian Academy of Sciences, 153045, Akademicheskaya st. 1, Ivanovo, Russia}

\author{Yury A. Budkov}
\email{ybudkov@hse.ru}
\affiliation{Laboratory of Computational Physics, HSE University, Tallinskaya st. 34, 123458 Moscow, Russia}
\affiliation{Frumkin Institute of Physical Chemistry and Electrochemistry, Russian Academy of Sciences, Leninsky Prospect 31-4, 119071 Moscow, Russia}

\begin{abstract}
We examine the concentration dependence of electrolyte shear viscosity by separating the relaxation of ionic correlations from unresolved local solvent response. In a solvent-referenced Rayleighian description, the collective contribution is expressed through the direct-correlation matrix, equilibrium structure factors, and Onsager mobilities. The long-wavelength transverse response leads to two Sylvester equations for the shear-induced covariance, and the Debye-H\"uckel limit recovers the Falkenhagen law. Local ion-solvent relaxation contributes to the regular concentration-dependent sector of the viscosity. For the restricted primitive model (RPM), the mean-spherical approximation (MSA) separates charge and neutral-density channels at equal ionic mobilities and incorporates finite-core and packing correlations beyond the dilute regime. We combine these RPM-MSA correlations with the exact unequal-mobility Debye-H\"uckel kinetic scale to construct a two-parameter interpolation for aqueous 1:1 electrolytes, in which a local coefficient controls the regular linear background and an effective diameter sets the short-range structural scale. Comparison with experimental viscosity data for a broad set of electrolytes shows that the finite-core MSA contribution captures nonlinear concentration dependences missed by a continuation of the dilute theory, including nonmonotonic behavior and high-concentration upturns. The results support a crossover from long-ranged ionic-atmosphere relaxation at low concentration to an increasing contribution from short-ranged structural correlations at higher concentration.
\end{abstract}

\maketitle

\section{Introduction}
\label{sec:introduction}

The concentration dependence of electrolyte viscosity is conventionally described at low salt concentration by the Jones-Dole expression \cite{JonesDole1929,JenkinsMarcus1995}
\begin{equation}
  \frac{\eta-\eta_0}{\eta_0}=A_C\sqrt{C_{\rm s}}+B_C C_{\rm s}+\cdots,
  \label{eq:JD_intro}
\end{equation}
where $C_{\rm s}$ is the salt molarity (mol/L), $\eta$ is the solution shear viscosity, $\eta_0$ is the pure-solvent viscosity at the same temperature, $A_C$ is the Falkenhagen coefficient with units $(\mathrm{L/mol})^{1/2}$, and $B_C$ is the regular coefficient with units $\mathrm{L/mol}$. The square-root term originates from the long-ranged relaxation of the ionic atmosphere, whereas the linear term collects contributions that remain analytic in concentration in the dilute limit. This dilute expansion, however, does not describe the full concentration dependence once pronounced nonlinear behavior develops. At finite concentrations, aqueous electrolyte viscosities can show substantial curvature and, in some systems, a viscosity minimum followed by a high-concentration upturn. Such behavior cannot be captured by a continuation of the dilute limiting form alone and motivates a description that retains the ionic-atmosphere limit while incorporating finite-size and short-ranged structural correlations.

Microscopic theories of electrolyte transport have long related transport coefficients to the relaxation of collective ionic fluctuations. The classical Onsager-Fuoss theory provided a nonequilibrium description of coupled ionic transport and viscous flow in the dilute regime~\cite{OnsagerFuoss1932}. Chandra and Bagchi subsequently developed a mode-coupling description of electrolyte viscosity in terms of the static and dynamic correlations of charge- and number-density fluctuations, recovering the classical dilute limiting behavior and examining departures from this limit at finite concentrations~\cite{ChandraBagchi2000Viscosity,ChandraBagchi2000Transport}. Related developments combined dynamical descriptions of ionic motion with the mean-spherical approximation (MSA) for equilibrium pair correlations, allowing finite ionic size and nonideal structure to enter transport calculations beyond the Debye-H\"uckel (DH) limit~\cite{DufrecheTurq2005}. Contreras-Aburto and N\"agele later formulated a many-component mode-coupling theory of electrolyte viscosity and shear relaxation that additionally accounts for hydrodynamic interactions and finite-size effects~\cite{ContrerasNagele2012,ContrerasNagele2013I,ContrerasNagele2013II}. More recently, correlation-induced viscous dissipation has been expressed directly in terms of equilibrium charge structure factors~\cite{Robin2024}, while stochastic-density approaches have provided closely related descriptions of ionic conductivity and its frequency dependence~\cite{DemeryDean2016,AvniAdarAndelmanOrland2022,BonneauAvniAndelmanOrland2024,Illien2025}. Despite differences in formalism, these approaches share a common physical picture: an imposed perturbation distorts equilibrium ionic correlations, and their subsequent relaxation produces an additional dissipative response.

In the present work, we formulate the collective correlation contribution to viscosity for a general multicomponent electrolyte in a matrix Rayleighian framework. The equilibrium structure enters through the direct-correlation and structure-factor matrices, whereas the relaxation kinetics is specified independently through the Onsager mobility matrix. This separation allows the correlation-viscosity expression to be derived without committing to a particular equilibrium closure and makes it possible to examine different structural approximations within the same dynamical framework. A matrix fluctuation formulation of solution viscosity provides the starting point for this construction~\cite{Budkov2025Viscosity}.

Collective ionic correlations, however, are not the only source of viscous dissipation in an electrolyte solution. Molecular-dynamics and Green-Kubo analyses by Kumar and Bagchi show that the viscosity contains contributions from several components of the microscopic shear stress, including solvent-solvent, ion-solvent, and ion-ion terms and their cross-correlations~\cite{KumarBagchi2023}. We therefore retain the unresolved local ion-solvent response as a separate phenomenological contribution rather than assigning the concentration-linear term to a single microscopic mechanism.

The equilibrium structural input required by the collective sector is itself a separate liquid-state problem. It can be specified through the matrix of direct correlation functions $c_{ab}(q)$ or, equivalently, through the static structure-factor matrix $S_{ab}(q)$. The corresponding thermodynamic matrix is obtained from the second functional derivative of the free-energy functional. These equilibrium quantities provide the input for the subsequent calculation of their shear-induced relaxation. Recent statistical-mechanical approaches provide more elaborate descriptions of this thermodynamic sector, including particle-insertion and fluctuation-potential formulations of ionic chemical potentials~\cite{Fraggedakis2026}, field-theoretic treatments of dielectric response and fluctuation corrections in polar or polarizable media~\cite{GrzeticDelaneyFredrickson2019}, and self-consistent descriptions of ionic correlations in inhomogeneous multivalent electrolytes~\cite{AgrawalWang2022}. Using these approaches in the viscosity calculation would require their homogeneous direct correlations or structure factors.

We recover the Debye-H\"uckel/Falkenhagen limit from the matrix theory and use the MSA for the restricted primitive model (RPM) to examine the effect of finite ionic size and neutral-density packing. For comparison with measured viscosities, the collective contribution is supplemented by one residual term linear in salt concentration. The resulting model is tested across aqueous electrolytes with different concentration dependences, including the minimum in KBr.

\section{Thermodynamic and dissipative description}
\label{sec:framework}

We consider a solution containing $N$ solute species with number densities $c_a(\mathbf r,t)$ and describe the solvent as an incompressible continuum. We use the solvent velocity $\mathbf v$ as the reference velocity and denote by $\mathbf v_a$ the mean velocity of solute species $a$. The corresponding particle flux relative to the solvent is $\mathbf w_a=c_a(\mathbf v_a-\mathbf v).$ Conservation of each solute species then gives
\begin{equation}
  \partial_t c_a+\grad\cdot(c_a\mathbf v+\mathbf w_a)=0,
  \qquad \grad\cdot\mathbf v=0.
  \label{eq:main_continuity}
\end{equation}
Here and below repeated species indices are summed. For comparison with experimental molar concentrations, we denote the salt number density by $c_{\rm s}$. When $C_{\rm s}$ is expressed in mol/L, $c_{\rm s}=10^3N_{\rm A}C_{\rm s},$ where $N_{\rm A}$ is Avogadro's constant.

We use the solvent velocity as the reference velocity because the solvent provides the continuum momentum field in the present description. In a general multicomponent mixture, this choice differs from the barycentric convention. If $M_a^{\rm (p)}$ is the mass of a solute particle, $\rho_m$ is the total mass density, and $\mathbf v_{\rm b}$ is the mass-averaged velocity, then
\begin{equation}
\mathbf v_{\rm b}=\mathbf v+\frac{1}{\rho_m}\sum_a M_a^{\rm (p)}\mathbf w_a,
\qquad
\mathbf w_a^{\rm b}=\mathbf w_a-\frac{c_a}{\rho_m}\sum_b M_b^{\rm(p)}\mathbf w_b .
\label{eq:frame_change_main}
\end{equation}
Accordingly, changing the reference velocity also transforms the relative fluxes and the corresponding Onsager mobility coefficients. When the solute contribution to the total mass flux is small, the solvent and barycentric velocities differ only weakly. At larger solute mass fractions this distinction may become important.

At absolute temperature $T$, let $\beta=(k_{\mathrm B}T)^{-1}$, where $k_{\mathrm B}$ is Boltzmann's constant. The equilibrium free-energy functional $\mathcal F$ defines the chemical potentials, $\mu_a=\delta\mathcal F/\delta c_a$. Linearization about a homogeneous state with bulk densities $\bar c_a$ gives
\begin{equation}
  \beta\,\delta\mu_a(\mathbf q)=\sum_b C_{ab}(q)\delta c_b(\mathbf q),\qquad
  C_{ab}(q)=\frac{\delta_{ab}}{\bar c_a}-c_{ab}(q),\qquad
  \mathbf S(q)=\mathbf C(q)^{-1}.
  \label{eq:main_thermo}
\end{equation}
Here $c_{ab}(q)$ is the Fourier transform of the Ornstein-Zernike direct correlation function, and $\mathbf S$ is the equilibrium partial structure-factor matrix in number-density normalization. We use the Fourier convention $f(\mathbf q)=\int \dd^3r\,e^{-\ii\mathbf q\cdot\mathbf r}f(\mathbf r)$ with $q=|\mathbf q|$, and denote the identity matrix by $\mathbf I$. At this stage the direct-correlation matrix is left unspecified. Debye-H\"uckel, MSA, and other liquid-state closures enter later only through this equilibrium input.

The nonequilibrium dynamics is formulated through a constrained Rayleighian consisting of the free-energy rate, a positive dissipation functional, and conservation/kinematic constraints~\cite{OnsagerMachlup1953,Doi2011}. For the concentration sector, variation of the Rayleighian gives the general linear relation
\begin{equation}
  w_{ai}(\mathbf r)=-\int\dd\mathbf r'\,\mathcal M_{ai,bj}(\mathbf r,\mathbf r')\,\partial'_j\mu_b(\mathbf r'),
  \label{eq:main_flux_nonlocal}
\end{equation}
where the mobility operator $\mathcal M$ is symmetric and positive in the Onsager sense. This form allows, in principle, for nonlocal hydrodynamic and collective transport effects.

For the explicit calculations below, we adopt the local approximation $\mathcal M_{ai,bj}(\mathbf r,\mathbf r')=L_{ab}\delta_{ij}\delta(\mathbf r-\mathbf r')$ and further use the diagonal form $L_{ab}=m_a\bar c_a\delta_{ab}$, $D_a=k_{\mathrm B}T m_a$, where $m_a$ and $D_a$ are the single-particle mobility and diffusion coefficient of species $a$, respectively. The diagonal form recovers independent-ion transport in the infinite-dilution limit and is retained here as a kinetic approximation at finite concentration. It neglects wave-number-dependent hydrodynamic interactions, off-diagonal collective mobilities and concentration-dependent transport coefficients, which may become important in concentrated electrolytes~\cite{ContrerasNagele2012,ContrerasNagele2013I}. Thus, improving the equilibrium correlations through a more accurate structural closure does not by itself improve the kinetic description.

The collective correlation sector described above does not resolve local ion-solvent relaxation. For completeness, Appendix~\ref{app:variational_full} presents a phenomenological Rayleighian decomposition of this local response into solvation-shell, solvent-network, and hydrodynamic contributions. These terms should be viewed as possible relaxation channels rather than as statistically independent microscopic modes, since the same solvent molecules and molecular rearrangements may contribute to more than one channel. In the practical viscosity model used below, these local mechanisms are not fitted separately. Their net contribution at linear order in salt concentration is retained through the residual coefficient $B_C$.

\section{Shear-induced correlations and viscosity}
\label{sec:corr}

An imposed shear flow distorts the equilibrium correlations of the ionic concentration fluctuations. We determine the resulting first-order correction to their covariance and obtain the correlation-induced viscosity from the long-wavelength transverse force response. The calculation is formulated for a general multicomponent electrolyte in terms of the equilibrium thermodynamic matrix and the Onsager mobility matrix. At this stage no particular liquid-state closure is assumed for the direct correlation functions. The Debye-H\"uckel and MSA approximations are introduced only later as specific equilibrium inputs.

Within the local mobility approximation introduced above, the solute flux relative to the solvent is written as
\begin{equation}
  \mathbf w_a=-L_{ab}\grad\mu_b+\mathbf j_a,
  \label{eq:stoch_flux}
\end{equation}
where $L_{ab}$ is the local Onsager mobility matrix and $\mathbf j_a$ is the fluctuating part of the flux. Consistency with equilibrium fluctuation-dissipation requires
\begin{equation}
  \left\langle j_{ai}(\mathbf r,t)j_{bj}(\mathbf r',t')\right\rangle
  =2\kb T L_{ab}\delta_{ij}\delta(\mathbf r-\mathbf r')\delta(t-t').
  \label{eq:noise_diff}
\end{equation}
Linearizing about a homogeneous equilibrium state, $c_a=\bar c_a+\delta c_a$, gives
\begin{equation}
  \partial_t\delta c_a(\mathbf r,t)={}\kb T L_{ab}\nabla^2
  \int\dd\mathbf r'\,C_{bc}(\mathbf r-\mathbf r')\delta c_c(\mathbf r',t)-\mathbf v\cdot\grad\delta c_a+\xi_a,
  \label{eq:lin_conc_real}
\end{equation}
where $\xi_a=-\grad\cdot\mathbf j_a$ is the stochastic concentration source. In Fourier space, and in the absence of the imposed flow, the deterministic part of Eq.~\eqref{eq:lin_conc_real} takes the relaxation form $\partial_t\delta\mathbf c=-\boldsymbol\Omega(q)\delta\mathbf c+\cdots$, with
\begin{equation}
  \boldsymbol\Omega(q)=\kb T q^2\mathbf L\mathbf C(q).
  \label{eq:Omega_q}
\end{equation}
Thus the relaxation rates are determined jointly by the equilibrium thermodynamic matrix $\mathbf C(q)$ and the kinetic matrix $\mathbf L$.

In equilibrium, the stationary covariance is
\begin{equation}
  \left\langle \delta c_a(\mathbf q)\delta c_b(\mathbf q')\right\rangle
  =(2\pi)^3\delta(\mathbf q+\mathbf q')S_{ab}(q),
  \qquad \mathbf S(q)=\mathbf C^{-1}(q).
  \label{eq:cov_eq}
\end{equation}

The stationary covariance follows directly from the linearized stochastic equation. With the imposed flow suppressed, $\partial_t\delta\mathbf c(\mathbf q,t)=-\boldsymbol\Omega(q)\delta\mathbf c(\mathbf q,t)+\boldsymbol\xi(\mathbf q,t)$. In the Fourier convention above, the noise covariance reads
\begin{equation}
  \left\langle\boldsymbol\xi(\mathbf q,t)
  \boldsymbol\xi(\mathbf q',t')^{\mathsf T}\right\rangle
  = (2\pi)^3\delta(\mathbf q+\mathbf q')\,
  2\kb Tq^2\mathbf L\,\delta(t-t').
  \label{eq:noise_fourier_main}
\end{equation}
The stationary matrix covariance consequently satisfies the Lyapunov equation
\begin{equation}
  \boldsymbol\Omega(q)\mathbf S(q)+\mathbf S(q)\boldsymbol\Omega(q)^{\mathsf T}
  =2\kb Tq^2\mathbf L.
  \label{eq:stationary_lyapunov_main}
\end{equation}
This identity is satisfied by $\mathbf S=\mathbf C^{-1}$, since $\mathbf C$ and $\mathbf L$ are symmetric, although their product need not be symmetric.

For later use, it is convenient to introduce the diagonal concentration matrix
\begin{equation}
  \mathbf X=\operatorname{diag}(\bar c_1,\bar c_2,\ldots)
  \label{eq:X_corr_general}
\end{equation}
and the matrix $\mathbf h(q)$ of total correlation functions through
\begin{equation}
  \mathbf S(q)=\mathbf X+\mathbf X\mathbf h(q)\mathbf X.
  \label{eq:S_h_relation}
\end{equation}
With the convention of Eq.~\eqref{eq:C_direct}, the multicomponent Ornstein-Zernike equation reads
\begin{equation}
  \mathbf h(q)=\mathbf c(q)+\mathbf c(q)\mathbf X\mathbf h(q),
  \label{eq:OZ_matrix}
\end{equation}
so that
\begin{equation}
  \mathbf h(q)=\left[\mathbf I-\mathbf c(q)\mathbf X\right]^{-1}\mathbf c(q)
  =\mathbf c(q)\left[\mathbf I-\mathbf X\mathbf c(q)\right]^{-1}.
  \label{eq:h_matrix_solution}
\end{equation}
The order of the matrices in Eq.~\eqref{eq:h_matrix_solution} is important for mixtures with unequal bulk concentrations.

In a weak imposed incompressible flow, the covariance acquires a correction linear in the average velocity. We write
\begin{equation}
  \left\langle\delta c_a(\mathbf p)\delta c_b(\mathbf q)\right\rangle
  =(2\pi)^3\delta(\mathbf p+\mathbf q)S_{ab}(q)+S^{(1)}_{ab}(\mathbf p,\mathbf q).
  \label{eq:S1_def}
\end{equation}
The advective term $-\mathbf v\cdot\grad\delta c_a$ couples Fourier amplitudes $\mathbf p$ and $\mathbf q$. Keeping the part linear in the imposed velocity, and using incompressibility $\mathbf k\cdot\bar{\mathbf v}(\mathbf k)=0$, the two advective terms acting on the equilibrium covariance combine into $i[\mathbf q\cdot\bar{\mathbf v}(\mathbf k)][\mathbf S(q)-\mathbf S(p)]$. The stationary correction must balance this source against relaxation of both wave numbers. This step does not require a specific equilibrium closure. It follows from the linearized fluctuation dynamics introduced above.

Let $\mathbf k=\mathbf p+\mathbf q$. The first-order nonequilibrium correction satisfies the Sylvester equation
\begin{align}
  p^2\mathbf L\mathbf C(p)\mathbf S^{(1)}(\mathbf p,\mathbf q)
  +q^2\mathbf S^{(1)}(\mathbf p,\mathbf q)\mathbf C(q)\mathbf L
  =\frac{\ii\,\mathbf q\cdot\bar{\mathbf v}(\mathbf k)}{\kb T}
  \left[\mathbf S(q)-\mathbf S(p)\right].
  \label{eq:Sylvester}
\end{align}
The shear-induced covariance is therefore controlled by the full thermodynamic and kinetic matrices, not by a single charge structure factor.

To extract shear viscosity from the force response, the longitudinal component must be removed. For the ideal chemical potential $\mu_a^{\mathrm{id}}=\kb T\ln(c_a\Lambda_a^3)$, where $\Lambda_a$ is the thermal de Broglie wavelength of species $a$, the corresponding force density satisfies
\begin{equation}
  -\sum_a c_a\partial_i\mu_a^{\mathrm{id}}
  =-\kb T\partial_i\sum_a c_a.
  \label{eq:ideal_force_main}
\end{equation}
For nonzero external wave vector $\mathbf k$, the transverse projector $P_{ij}^{\perp}(\mathbf k)=\delta_{ij}-k_i k_j/k^2$ satisfies $\sum_jP_{ij}^{\perp}k_j=0$. The transverse projection of the ideal force therefore vanishes. This eliminates its \emph{direct} contribution, not its thermodynamic contribution $\delta_{ab}/\bar c_a$ in Eq.~\eqref{eq:main_thermo}.

After absorbing the ideal gradient into the pressure, the configurational force that contributes to the transverse response is
\begin{equation}
  \mathbf G_{\rm corr}=-\sum_a c_a\grad\mu_a^{\rm ex},
  \label{eq:G_corr_def}
\end{equation}
Keeping the quadratic contribution in concentration fluctuations gives
\begin{equation}
  \bar{\mathbf G}_{\rm corr}(\mathbf k)=\kb T\int\frac{\dd\mathbf q}{(2\pi)^3}\,\ii\mathbf q\,
  \Tr\left[\mathbf c(q)\mathbf S^{(1)}(\mathbf k-\mathbf q,\mathbf q)\right].
  \label{eq:Gcorr_S1}
\end{equation}
In the long-wavelength limit the transverse part has the viscous form
\begin{equation}
  \bar{\mathbf G}_{\rm corr}(\mathbf k)\simeq -k^2\Delta\eta_{\rm corr}\,\bar{\mathbf v}(\mathbf k).
  \label{eq:eta_corr_def}
\end{equation}

A useful explicit reduction can be obtained without specifying any model for $c_{ab}(q)$. We now specialize only the kinetic sector to a diagonal local mobility,
\begin{equation}
  L_{ab}=m_a\bar c_a\delta_{ab},
  \qquad D_a=\kb T m_a,
  \label{eq:diag_mobility_corr}
\end{equation}
where $m_a$ is the single-particle mobility of species $a$ and $D_a$ is its infinite-dilution diffusion coefficient. The direct and total correlation functions remain completely arbitrary.

The long-wavelength expansion can be followed explicitly before the angular integrals are taken. With $\mathbf p=\mathbf k-\mathbf q$, write $u=(\mathbf k\cdot\mathbf q)/q$ and retain $|\mathbf k|/q$ as the perturbative parameter. Then
\begin{align}
  |\mathbf k-\mathbf q| &=q-u+\frac{k^2-u^2}{2q}+O(k^3),\\
  \mathbf S(q)-\mathbf S(|\mathbf k-\mathbf q|)
  &=u\mathbf S'(q)-\frac{k^2-u^2}{2q}\mathbf S'(q)
    -\frac{u^2}{2}\mathbf S''(q)+O(k^3).
  \label{eq:covariance_expansion_main}
\end{align}
Moreover $\boldsymbol\Omega(|\mathbf k-\mathbf q|)=\boldsymbol\Omega(q)-u\boldsymbol\Omega'(q)+O(k^2)$. The solution to second order in the external wave vector can be parameterized as
\begin{align}
  \mathbf S^{(1)}(\mathbf k-\mathbf q,\mathbf q)
  ={}&i[\mathbf q\cdot\bar{\mathbf v}(\mathbf k)]\left[-2qu\,\mathbf U(q)+k^2\mathbf U(q)
  +2q^2u^2\mathbf V(q)\right]+O(k^3\bar v).
  \label{eq:covariance_UV_ansatz}
\end{align}
The coefficients in this ansatz define the normalizations of $\mathbf U$ and $\mathbf V$. To verify them, write $\mathcal L_q[\mathbf Z]=\boldsymbol\Omega(q)\mathbf Z+\mathbf Z\boldsymbol\Omega(q)^{\mathsf T}$. The coefficient of $u$ in Eq.~\eqref{eq:Sylvester} gives $\mathcal L_q[-2q\mathbf U]=\mathbf S'$, while the coefficient of $k^2$ gives $\mathcal L_q[\mathbf U]=-\mathbf S'/(2q)$. The coefficient of $u^2$ contains the difference between $\mathbf S'/2q$ and $\mathbf S''/2$ as well as $-\boldsymbol\Omega'(-2q\mathbf U)$ from the relaxation operator at wave vector $\mathbf p$. Matching that coefficient yields the second Sylvester equation below. This calculation is performed before angular averaging, and does not require a scalar charge-mode assumption. Angular contractions are listed in Appendix~\ref{app:angular_averages}.

The same $\boldsymbol\Omega(q)$ governs the equilibrium relaxation and the linear shear-induced covariance correction. With the diagonal mobility in Eq.~\eqref{eq:diag_mobility_corr},
\begin{equation}
  \Omega_{ab}(q)=\kb T m_a q^2\left[\delta_{ab}-\bar c_a c_{ab}(q)\right].
  \label{eq:Omega_diag_corr}
\end{equation}
A prime below denotes differentiation with respect to the scalar wave number $q$. The matrices $\mathbf U$ and $\mathbf V$ are determined by the two Sylvester equations
\begin{equation}
  \sum_c\left[\Omega_{ac}(q)U_{cb}(q)+U_{ac}(q)\Omega_{bc}(q)\right]
  =-\frac{\bar c_a\bar c_b}{2q}\,h'_{ab}(q),
  \label{eq:Ucorr}
\end{equation}
\begin{align}
  \sum_c\left[\Omega_{ac}(q)V_{cb}(q)+V_{ac}(q)\Omega_{bc}(q)\right]
  ={}&\frac{\bar c_a\bar c_b}{4q^3}
  \left[h'_{ab}(q)-q h''_{ab}(q)\right]
  \nonumber\\
  &-\sum_c\frac{\Omega'_{ac}(q)}{q}U_{cb}(q).
  \label{eq:Vcorr}
\end{align}
In matrix notation the left-hand sides are $\boldsymbol\Omega\mathbf U+\mathbf U\boldsymbol\Omega^{\mathsf T}$ and $\boldsymbol\Omega\mathbf V+\mathbf V\boldsymbol\Omega^{\mathsf T}$, respectively. The transpose is essential because $\boldsymbol\Omega$ is generally not symmetric when the single-particle mobilities are species dependent. The last term in Eq.~\eqref{eq:Vcorr} follows from $\boldsymbol\Omega'(q)/q=2\kb T[\mathbf L\mathbf C(q)+(q/2)\mathbf L\mathbf C'(q)]$, and is therefore not an independent kinetic object.

Once Eqs.~\eqref{eq:Ucorr} and \eqref{eq:Vcorr} have been solved, the correlation-induced contribution to the shear viscosity is
\begin{equation}
  \Delta\eta_{\rm corr}
  =\frac{\kb T}{6\pi^2}\int_0^\infty\dd q\,q^4
  \sum_{a,b}c_{ab}(q)
  \left[U_{ab}(q)+\frac{2}{5}q^2V_{ab}(q)\right].
  \label{eq:eta_corr_UV}
\end{equation}
For completeness, take $\mathbf k$ along the third Cartesian axis and the imposed transverse velocity along the first. In Eq.~\eqref{eq:Gcorr_S1}, the $O(k)$ term of Eq.~\eqref{eq:covariance_UV_ansatz} vanishes after angular integration because it is odd under $q_3\mapsto-q_3$. The two surviving $O(k^2)$ terms are weighted by $\langle q_1^2\rangle_\Omega=q^2/3$ and $\langle q_1^2q_3^2\rangle_\Omega=q^4/15$, respectively. Their ratio gives $2/5$ in Eq.~\eqref{eq:eta_corr_UV}. Since the equilibrium state is isotropic, the result holds for any transverse orientation.

Equations~\eqref{eq:h_matrix_solution}, \eqref{eq:Omega_diag_corr}-\eqref{eq:eta_corr_UV} give the correlation contribution within linearized overdamped dynamics and the local diagonal-mobility approximation. They require only the equilibrium direct-correlation matrix $\mathbf c(q)$, the bulk concentrations, and the species mobilities. In particular, no Debye-H\"uckel, MSA, reference interaction site model (RISM), or other structural closure has been assumed in their derivation. Such approximations enter only through the chosen equilibrium input $c_{ab}(q)$.

For a single solute, Eqs.~\eqref{eq:Ucorr}-\eqref{eq:eta_corr_UV} reduce to the previously obtained result~\cite{Budkov2025Viscosity}
\begin{equation}
  \Delta\eta_{\rm corr}
  =\frac{\bar c^3}{120\pi^2L}
  \int_0^\infty\dd q\,q^2
  \frac{[h'(q)]^2}{1+\bar c h(q)},
  \qquad L=m\bar c,
  \label{eq:single_solute_h}
\end{equation}
or, equivalently, using $h(q)=c(q)/[1-\bar c c(q)]$,
\begin{equation}
  \Delta\eta_{\rm corr}
  =\frac{\bar c^3}{120\pi^2L}\int_0^\infty\dd q\,q^2
  \frac{[c'(q)]^2}{[1-\bar c c(q)]^3}.
  \label{eq:single_solute}
\end{equation}
Thus the scalar result is recovered as a special case, whereas for multicomponent electrolytes the coupled Sylvester problem retains the full matrix character of the correlations and of the relaxation kinetics.

\section{Debye-H\"uckel and MSA structural limits}
\subsection{Debye-H\"uckel limit}
\label{sec:DH}

For a binary electrolyte with cation valency $p>0$ and anion valency $n>0$, we write
\begin{equation}
  z_+=p,
  \qquad z_-=-n,
  \qquad \mathbf z=\begin{pmatrix}p\\-n\end{pmatrix}.
  \label{eq:zvec_main}
\end{equation}
The bulk concentrations obey electroneutrality,
\begin{equation}
  p\bar c_+ = n\bar c_-.
  \label{eq:electroneutral_main}
\end{equation}
Equivalently, for a salt concentration $c_{\rm s}$ one may write
\begin{equation}
  \bar c_+=n c_{\rm s},
  \qquad
  \bar c_-=p c_{\rm s}.
  \label{eq:salt_conc_main}
\end{equation}
In the Debye-H\"uckel approximation the direct-correlation matrix is
\begin{equation}
  \mathbf c(q)=-\frac{4\pi\ell_B}{q^2}\,\mathbf z\mathbf z^T.
  \label{eq:DH_c_general_main}
\end{equation}
With
\begin{equation}
  \mathbf X=\operatorname{diag}(\bar c_+,\bar c_-),
  \label{eq:Xmat_main}
\end{equation}
the thermodynamic matrix is
\begin{equation}
  \mathbf C(q)=\mathbf X^{-1}+\frac{4\pi\ell_B}{q^2}\,\mathbf z\mathbf z^T.
  \label{eq:C_DH_general_main}
\end{equation}
The corresponding structure-factor matrix is obtained by the Sherman-Morrison formula,
\begin{equation}
  \mathbf S(q)=\mathbf X-
  \frac{4\pi\ell_B}{q^2+\kappa^2}
  (\mathbf X\mathbf z)(\mathbf X\mathbf z)^T,
  \label{eq:S_DH_general_main}
\end{equation}
where $\kappa$ is the inverse Debye screening length and $\ell_B=e^2/(4\pi\varepsilon_0\varepsilon_r\kb T)$ is the Bjerrum length, with $e$ the elementary charge, $\varepsilon_0$ the vacuum permittivity and $\varepsilon_r$ the solvent relative dielectric permittivity. Thus
\begin{equation}
  \kappa^2=4\pi\ell_B\mathbf z^T\mathbf X\mathbf z
  =4\pi\ell_B\left(p^2\bar c_+ + n^2\bar c_-\right)
  =4\pi\ell_Bpn(p+n)c_{\rm s}.
  \label{eq:kappa_general_main}
\end{equation}

Substitution of Eqs.~\eqref{eq:C_DH_general_main} and \eqref{eq:S_DH_general_main} into the general $\mathbf U$-$\mathbf V$ equations, Eqs.~\eqref{eq:Ucorr} and \eqref{eq:Vcorr}, gives a closed binary Debye-H\"uckel problem for arbitrary valencies and arbitrary ion diffusivities. The direct vectorized solution of those same Sylvester equations is given in Appendix~\ref{app:sylvester_electrolytes}. No second set of auxiliary matrices is introduced there. The general $p:n$ expression is evaluated in Appendix~\ref{app:sylvester_electrolytes}, including the dependence on unequal ion diffusivities. The limiting expressions most relevant here are simpler.

Several limiting cases are simple. If the ion diffusivities are equal, $D_+=D_-=D$, the result is independent of valency except through the Debye parameter:
\begin{equation}
  \Delta\eta_{\rm corr}^{\rm DH}
  =\frac{\kb T\kappa}{480\pi D}.
  \label{eq:Falkenhagen_general_equalD}
\end{equation}
For a symmetric $z:z$ electrolyte with unequal diffusivities,
\begin{equation}
  \kappa^2=8\pi\ell_B z^2c,
  \label{eq:kappa_zz_main}
\end{equation}
Here $c$ is the number density of either ionic species, equal to the salt number density for a symmetric $z:z$ electrolyte. The direct $\mathbf U$-$\mathbf V$ solution then gives
\begin{equation}
  \Delta\eta_{\rm corr}^{z:z}=\frac{\kb T\kappa}{960\pi}
  \frac{(D_++D_-)^2-4(3-2\sqrt2)(D_+-D_-)^2}
  {(D_++D_-)D_+D_-}.
  \label{eq:unequal_D_main}
\end{equation}
The same formula applies to the $1:1$ case with $z=1$. If $D_+=D_-=D$, Eq.~\eqref{eq:unequal_D_main} reduces to Eq.~\eqref{eq:Falkenhagen_general_equalD}.

A characteristic ionic-atmosphere relaxation time scales as
\begin{equation}
  \tau_{\rm atm}\sim \frac{1}{D_{\rm eff}\kappa^2},
  \label{eq:tau_atm_main}
\end{equation}
where $D_{\rm eff}$ is a diffusivity scale associated with the charge-relaxation eigenmode (not yet the interpolation parameter $D_{\rm eff}^{\rm DH}$ defined below). At low concentration this time scales as $c_{\rm s}^{-1}$, whereas local solvation-shell and water-network times need not show this Debye scaling.

\subsection{Finite-core correction: RPM-MSA}
\label{sec:MSA}
\label{sec:MSA_RPM_main}

The Debye-H\"uckel result is the leading low-concentration limit of the correlation sector. A natural next structural level is the MSA for the RPM, in which the ions are charged hard spheres of common diameter \(a\), valencies \(z_+=1\), \(z_-=-1\), and equal bulk concentrations \(c\). For this 1:1 RPM, \(c=c_{\rm s}\) is also the salt number density. The MSA closure combines the exact core condition \(g_{ab}(r)=0\) for \(r<a\) with the Coulombic direct correlation outside the core. For the RPM this gives an analytical electrostatic direct-correlation function, originally obtained in the classical MSA solution of Waisman, Lebowitz, Blum, H{\o}ye, and Hiroike~\cite{WaismanLebowitz1970,WaismanLebowitz1972I,WaismanLebowitz1972II,Blum1975,BlumHoye1977,Hiroike1977}.

For equal ion diffusivities, \(D_+=D_-=D\), the number and charge channels decouple. Writing the RPM-MSA direct-correlation matrix as \(c_{ab}^{\rm MSA}=c_{\rm HS}+z_a z_b c_{\rm el}^{\rm MSA}\), the full configurational correlation viscosity is the sum of independent number- and charge-channel terms,
\begin{equation}
  \Delta\eta_{\rm corr}^{\rm RPM-MSA}=\Delta\eta_N^{\rm MSA}+\Delta\eta_Z^{\rm MSA},
  \label{eq:MSA_full_split_main}
\end{equation}
where
\begin{align}
  \Delta\eta_N^{\rm MSA}&=\frac{c^2}{30\pi^2m}\int_0^\infty\dd q\,q^2
  \frac{[c_{\rm HS}'(q)]^2}{[1-2c\,c_{\rm HS}(q)]^3},
  \label{eq:MSA_number_main}\\
  \Delta\eta_Z^{\rm MSA}&=\frac{c^2}{30\pi^2m}\int_0^\infty\dd q\,q^2
  \frac{[c_{\rm el}^{\rm MSA\,\prime}(q)]^2}{[1-2c\,c_{\rm el}^{\rm MSA}(q)]^3},
  \qquad m=\frac{D}{\kb T}.
  \label{eq:MSA_eta_main}
\end{align}
The number channel is regular and starts at order \(c^2\). The nonanalytic Falkenhagen contribution belongs to the charge channel. In the limit \(a\to0\), \(c_{\rm el}^{\rm MSA}(q)\to-4\pi\ell_B/q^2\), and Eq.~\eqref{eq:MSA_eta_main} reduces to the Falkenhagen law. Consequently, if the full RPM-MSA structural input is used, an additional phenomenological \(C_2c^2\) term should not be appended to represent the same regular pair-correlation physics.

It is useful to write the electrostatic charge-channel MSA result in the scaled form
\begin{equation}
  \Delta\eta_Z^{\rm MSA}
  =\frac{\kb T\kappa}{480\pi D}\,\Phi_{\rm MSA}(x),
  \qquad x=\kappa a,
  \label{eq:MSA_scaled_main}
\end{equation}
where \(\kappa^2=8\pi\ell_B c\). The small-core expansion obtained in Appendix~\ref{app:MSA_RPM} is
\begin{equation}
  \Phi_{\rm MSA}(x)=1+\frac34x^2-\frac76x^3+O(x^4|\ln x|).
  \label{eq:MSA_phi_expansion_main}
\end{equation}
The Debye-H\"uckel limit requires $\Phi_{\rm MSA}(x)\to1$ as $x\to0$. The MSA result further shows that the leading finite-core correction is quadratic in $x$, with no linear term. The coefficient \(3/4\) is the same leading correction obtained by replacing the Coulomb kernel by a simple finite-distance cutoff. This agreement explains why cutoff theories can capture the first hard-core correction. The next term, however, is negative in MSA. The variable \(x=\kappa a\) controls the departure of the charge-relaxation stress from the point-ion regime. For \(\kappa a\ll1\), the Falkenhagen description is asymptotically controlled. When \(\kappa a\) becomes of order unity, the alternating signs of the first finite-core corrections show that the leading positive term alone cannot be used as a controlled extrapolation. The full MSA expression is then required. The neutral packing channel also becomes increasingly important. The relative magnitude of these terms must be determined from the complete MSA expressions once $\kappa a$ is no longer small.

\section{Comparison with experimental viscosities}
\label{sec:experimental}
We now compare the correlation-viscosity expressions with experimental data beyond the dilute regime. The aim is to assess whether the finite-core and neutral-density correlations introduced by the RPM-MSA description capture the nonlinear concentration dependence that is absent from a continuation of the Falkenhagen limiting law. We consider a broad set of aqueous 1:1 electrolytes and construct a reduced interpolation that combines the MSA structural input with the exact unequal-mobility Debye-H\"uckel limit.
\begin{equation}
  \Delta\eta_{\rm corr}^{\rm DH}
  \equiv \frac{\kb T\kappa}{480\pi D_{\rm eff}^{\rm DH}},
  \qquad
  D_{\rm eff}^{\rm DH}
  =\frac{2D_+D_-(D_++D_-)}
  {(D_++D_-)^2-4(3-2\sqrt2)(D_+-D_-)^2}.
  \label{eq:Deff_DH_numerics}
\end{equation}

This definition reproduces the exact unequal-mobility Debye-H\"uckel result and reduces to \(D_{\rm eff}^{\rm DH}=D\) when \(D_+=D_-=D\). The RPM-MSA charge and number channels derived in Sec.~IV decouple exactly only for equal ion diffusivities. To apply the structural result to electrolytes with $D_+\neq D_-$, we retain $D_{\rm eff}^{\rm DH}$ as the kinetic scale of the charge channel, thereby preserving the exact dilute limit, and use the harmonic-mean diffusivity \(D_H=2D_+D_-/(D_++D_-)\) for the number channel. The latter choice is an interpolation for unequal mobilities rather than a consequence of exact charge-number decoupling. A common effective diameter $a$ is used in the MSA structural input of both channels. The working expression is
\begin{equation}
  \frac{\eta-\eta_0}{\eta_0}
  = B_C C_{\rm s}
  +\frac{\Delta\eta_Z^{\rm MSA}
  \!\left(c_{\rm s};a,D_{\rm eff}^{\rm DH}\right)
  +\Delta\eta_N^{\rm MSA}
  \!\left(c_{\rm s};a,D_H\right)}{\eta_0},
  \qquad
  c_{\rm s}=10^3N_{\rm A}C_{\rm s}.
  \label{eq:hybrid_MSA_numerics}
\end{equation}
In Eq.~\eqref{eq:hybrid_MSA_numerics}, \(B_C C_{\rm s}\) is the residual contribution linear in salt concentration after subtraction of the calculated correlation terms. It may contain local one-ion contributions. The charge channel contains the Falkenhagen \(\sqrt{C_{\rm s}}\) asymptotics and its finite-core MSA corrections, whereas the number channel describes regular excluded-volume correlations and begins at order \(C_{\rm s}^2\). Equation~\eqref{eq:hybrid_MSA_numerics} therefore recovers the Jones-Dole form in the dilute limit while retaining the full RPM-MSA structural contribution at higher concentrations. For unequal diffusivities, it should be regarded as an interpolation constrained by the exact Debye-H\"uckel limit, rather than as an exact solution of the unequal-mobility MSA dynamics.

The two adjustable parameters, $B_C$ and $a$, enter different parts of the model. Processes not resolved by the RPM, such as solvation-shell relaxation, changes in the water-network rheology, hydrodynamic stresslets, and their couplings, may contribute to the fitted $B_C$. This coefficient can have either sign. The effective diameter $a$ enters the equilibrium direct correlations and determines the finite-core and packing corrections within the RPM-MSA description. It is a structural parameter of the reduced model rather than a bare ionic diameter. Neither parameter separately identifies a microscopic relaxation process.

The reduced model therefore contains quantities of different status: some follow from the general matrix theory, some are supplied by the equilibrium and kinetic approximations or by external data, and only $B_C$ and $a$ are adjusted to the viscosity measurements. Table~\ref{tab:status_inputs} summarizes these distinctions.

\begin{table}[t]
\caption{Status of the quantities entering the correlation theory and the reduced
viscosity model.}
\label{tab:status_inputs}
\begin{ruledtabular}
\begin{tabular}{
p{0.22\columnwidth}
p{0.23\columnwidth}
p{0.47\columnwidth}
}
Quantity & Status & Role \\[2pt]
\hline

$\mathbf c(q)$
&Equilibrium structural input
&Direct-correlation matrix specified by the chosen liquid-state closure\\[3pt]

$\mathbf C(q),\,\mathbf S(q)$
&Calculated
&Thermodynamic and structure-factor matrices obtained from $\mathbf c(q)$\\[3pt]

$\mathbf L,\,D_a$
&Kinetic input / approximation
&Local diagonal mobility. Infinite-dilution single-ion diffusion
coefficients are taken from literature\\[3pt]

$\mathbf U(q),\,\mathbf V(q)$
&Calculated
&Solutions of the shear-response Sylvester equations\\[3pt]

$\eta_0(T),\varepsilon_r(T),\rho_w(T)$
&External input&Pure-water viscosity, dielectric permittivity, and mass density from empirical correlations (Supplementary Sec.~S3)\\[3pt]

$D_{\rm eff}^{\rm DH}$
&Derived&Effective kinetic scale defined by the exact unequal-diffusivity
Debye-H\"uckel charge-channel result\\[3pt]

$D_H$
&Interpolation
&Harmonic-mean diffusivity used for the MSA neutral-density channel at
unequal ion diffusivities\\[3pt]

$B_C$
&Fitted
&Residual coefficient of the contribution linear in salt concentration
\\[3pt]

$a$
&Fitted
&Effective structural diameter entering the RPM-MSA charge and
neutral-density correlations
\end{tabular}
\end{ruledtabular}
\end{table}
\FloatBarrier

The experimental comparison uses published viscosity data and critically evaluated compilations. Lalibert\'e provides a broad compilation of viscosity data for aqueous single-solute systems~\cite{Laliberte2007}. For NaBr and KBr we additionally use the systematic concentration- and temperature-dependent measurements of Isono~\cite{Isono1984}, and the temperature dependence of concentrated electrolyte solutions is checked against Goldsack and Franchetto~\cite{GoldsackFranchetto1978}. The HCl data are compared with the measurements of Nishikata, Ishii, and Ohta~\cite{Nishikata1981HCl}. For concentrated alkali hydroxides we use the measurements of Sipos, Hefter, and May and, for KOH over an extended temperature range, the compilation of Hodges \emph{et al.}~\cite{Sipos2000MOH,Hodges2023KOH}. Potassium-acetate data are taken from Banipal \emph{et al.}~\cite{Banipal2008Acetates}. The single-ion diffusion coefficients entering Eq.~\eqref{eq:Deff_DH_numerics} are taken from infinite-dilution tabulations, in particular the compilation of Van\'ysek~\cite{Vanysek2015}, and rescaled to the isotherm temperature using the Stokes-Einstein temperature dependence specified in Supplementary Sec.~S3. They are not fitted to the viscosity data. The pure-water viscosity, relative permittivity, and mass density are obtained from the correlations of Kestin \emph{et al.}~\cite{Kestin1978WaterViscosity}, Malmberg and Maryott~\cite{Malmberg1956WaterPermittivity}, and Kell~\cite{Kell1975WaterDensity}, respectively. Their explicit forms and extrapolation ranges are given in Supplementary Sec.~S3. Complete concentration-dependent fits, the corresponding temperature-dependence panels, and per-isotherm fit parameters are provided in the Supplementary Material.

The dataset contains 216 isotherms for 22 electrolytes, with 3824 observations in the MSA fitting range $m\leq20$ mol/kg. Experimental molalities are converted to molarities according to $C_{\rm s}=m\rho_w(T)/[1000(1+mM_{\rm s})]$, with $\rho_w$ the pure-water mass density in kg/m$^3$ and $M_{\rm s}$ the salt molar mass in kg/mol. The use of $\rho_w$ rather than the solution density is an approximation whose effect increases at high concentration. The resulting molarity is used consistently in the screening parameter, packing fraction, and local concentration term. The fits use the weights $w_i=[0.05\,\eta_{{\rm exp},i}/\eta_0]^{-2}$, where $\eta_{{\rm exp},i}$ is the measured viscosity, corresponding to an assumed common relative weighting convention rather than source-specific experimental uncertainties. For a fixed effective diameter $a$, the optimal $B_C$ is obtained analytically, leaving a one-dimensional optimization in $a$. We restrict the fitted diameter to $2\leq a\leq10$~\AA\ and require $\phi<0.7$, where $\phi=\pi c_{\rm s}a^3/3$ is the total hard-sphere packing fraction for the 1:1 RPM. The packing fraction is not clipped. For the pooled comparison, the concentration-coverage criterion uses the salt-specific 70th percentile of the maximum molalities of the isotherms as its threshold. This empirical criterion selects isotherms extending to higher concentrations, where the differences between the DH and MSA results become more pronounced. All individual isotherms are reported in the Supplementary Material.

Figure~\ref{fig:R2_comparison} compares the weighted coefficients of determination $R_w^2$ for the Debye-H\"uckel and hybrid MSA descriptions. For observations $y_i=(\eta_{{\rm exp},i}-\eta_0)/\eta_0$ and corresponding model values $\widehat y_i$, we define $R_w^2=1-\sum_i w_i(y_i-\widehat y_i)^2/\sum_i w_i(y_i-\overline y_w)^2$, where $\overline y_w=\sum_i w_i y_i/\sum_iw_i$ is the weighted mean within an isotherm. For the salt-level comparison we pool the numerator and denominator sums over the selected isotherms, subtracting the weighted mean of each isotherm separately in the denominator (Supplementary Sec.~S4). The Debye--H\"uckel description performs well for systems whose measurements remain close to the dilute regime, but its accuracy generally decreases as the concentration range is extended. In contrast, the hybrid \(\mathrm{MSA}_{Z+N}\) model gives \(R_w^2\) close to unity for almost all alkali halides and polyatomic-ion salts and substantially improves the description of the Grotthuss-active systems as well. NaOH remains the clearest outlier, consistent with the limitations of representing hydroxide transport and solvation within a restricted-primitive-model description.

\begin{figure}[t]
  \centering
  \includegraphics[width=0.98\linewidth]{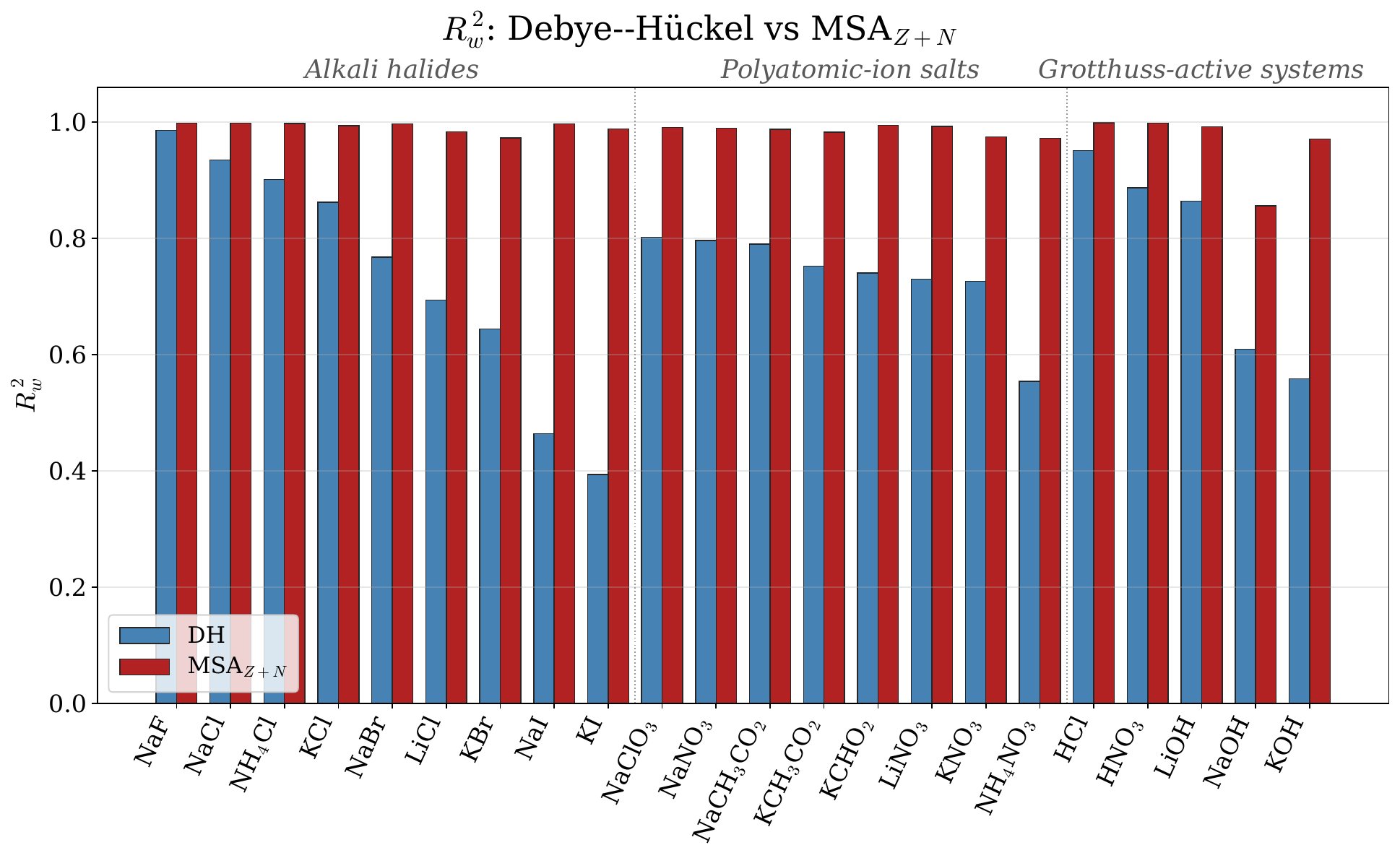}
  \caption{Weighted coefficients of determination \(R_w^2\) for Debye-H\"uckel and hybrid \(\mathrm{MSA}_{Z+N}\) fits in the numerical dataset. The figure includes 22 systems. Table~\ref{tab:aggregate} lists 18 of the 22 electrolytes. The individual results for the other four (NaClO$_3$, NaCH$_3$CO$_2$, LiNO$_3$, and HNO$_3$) are given in the Supplementary Material. Experimental data are from Refs.~\cite{Laliberte2007,Isono1984,GoldsackFranchetto1978,Nishikata1981HCl,Sipos2000MOH,Hodges2023KOH,Banipal2008Acetates}.}
  \label{fig:R2_comparison}
\end{figure}

Table~\ref{tab:aggregate} lists the aggregate fit-quality measures for 18 of the 22 electrolytes in Fig.~\ref{fig:R2_comparison}, along with their fitted diameters at $25\,^{\circ}{\rm C}$. The four additional electrolytes appear in the figure and in the Supplementary Material but are not tabulated here. We report the fitted MSA diameter at $25\,^{\circ}{\rm C}$, $a(25\,^{\circ}{\rm C})$, to compare electrolytes at one temperature. It remains an effective parameter, not an independently measured ion size. To make the comparison between the two structural descriptions meaningful, the two weighted coefficients of determination are evaluated over the same concentration interval. The Debye-H\"uckel curve is refitted on that interval with only the regular coefficient \(B_C\) adjustable, whereas the single-ion diffusion coefficients remain fixed at their literature values. The systematic increase of \(R_w^2\) produced by the hybrid model is therefore not a consequence of comparing different concentration windows. In the concentration-dependent panels, the DH continuation instead uses the analytical \(A_C\sqrt{C_{\rm s}}+B_C C_{\rm s}\) expression with \(B_C\) fitted on \(m\leq0.5\) mol/kg, falling back to the full isotherm if fewer than three points are available. Same-range DH refits are used for the aggregate comparison and for the temperature dependence of $B_C$. Part of the improvement is expected because the MSA model has one additional fitted structural parameter. The comparison therefore establishes descriptive accuracy on a common concentration range, not an independent prediction with the same number of adjustable parameters.

\begin{table}[!t]
  \centering
  \caption{Aggregate fit quality for the aqueous 1:1 electrolytes considered in the numerical analysis. The effective MSA diameter is reported at \(25\,^{\circ}{\rm C}\) to provide a common room-temperature structural reference. Both weighted coefficients of determination are calculated over the same concentration range. For the Debye-H\"uckel comparison, only \(B_C\) is refitted on the MSA concentration range.}
  \label{tab:aggregate}
  \small
  \setlength{\tabcolsep}{8pt}
  \begin{tabular}{lccc}
    \toprule
    Electrolyte & \(a(25\,^{\circ}{\rm C})\) (\AA) & \(R^2_{w,\mathrm{DH}}\) & \(R^2_{w,\mathrm{MSA}}\) \\
    \midrule
    \multicolumn{4}{l}{\textit{Alkali halides}} \\
    NaF & 6.99 & 0.9855 & 0.9978 \\
    NaCl & 5.10 & 0.9349 & 0.9983 \\
    NaBr & 5.34 & 0.7675 & 0.9971 \\
    NaI & 5.73 & 0.4641 & 0.9971 \\
    KCl & 4.90 & 0.8620 & 0.9935 \\
    KBr & 5.31 & 0.6441 & 0.9725 \\
    KI & 5.52 & 0.3935 & 0.9882 \\
    LiCl & 4.46 & 0.6940 & 0.9832 \\
    \midrule
    \multicolumn{4}{l}{\textit{Polyatomic-ion salts}} \\
    NH$_4$Cl & 4.23 & 0.9009 & 0.9972 \\
    NH$_4$NO$_3$ & 4.47 & 0.5542 & 0.9717 \\
    KNO$_3$ & 5.57 & 0.7261 & 0.9741 \\
    NaNO$_3$ & 5.01 & 0.7961 & 0.9893 \\
    KCHO$_2$ & 4.76 & 0.7403 & 0.9942 \\
    KCH$_3$CO$_2$ & 5.28 & 0.7523 & 0.9823 \\
    \midrule
    \multicolumn{4}{l}{\textit{Grotthuss-active systems}} \\
    HCl & 4.00 & 0.9509 & 0.9985 \\
    LiOH & 5.48 & 0.8639 & 0.9922 \\
    KOH & 4.68 & 0.5585 & 0.9709 \\
    NaOH & 4.66 & 0.6094 & 0.8559 \\
    \bottomrule
  \end{tabular}
\end{table}

\begin{figure}[t]
  \centering
  \includegraphics[width=0.98\linewidth]{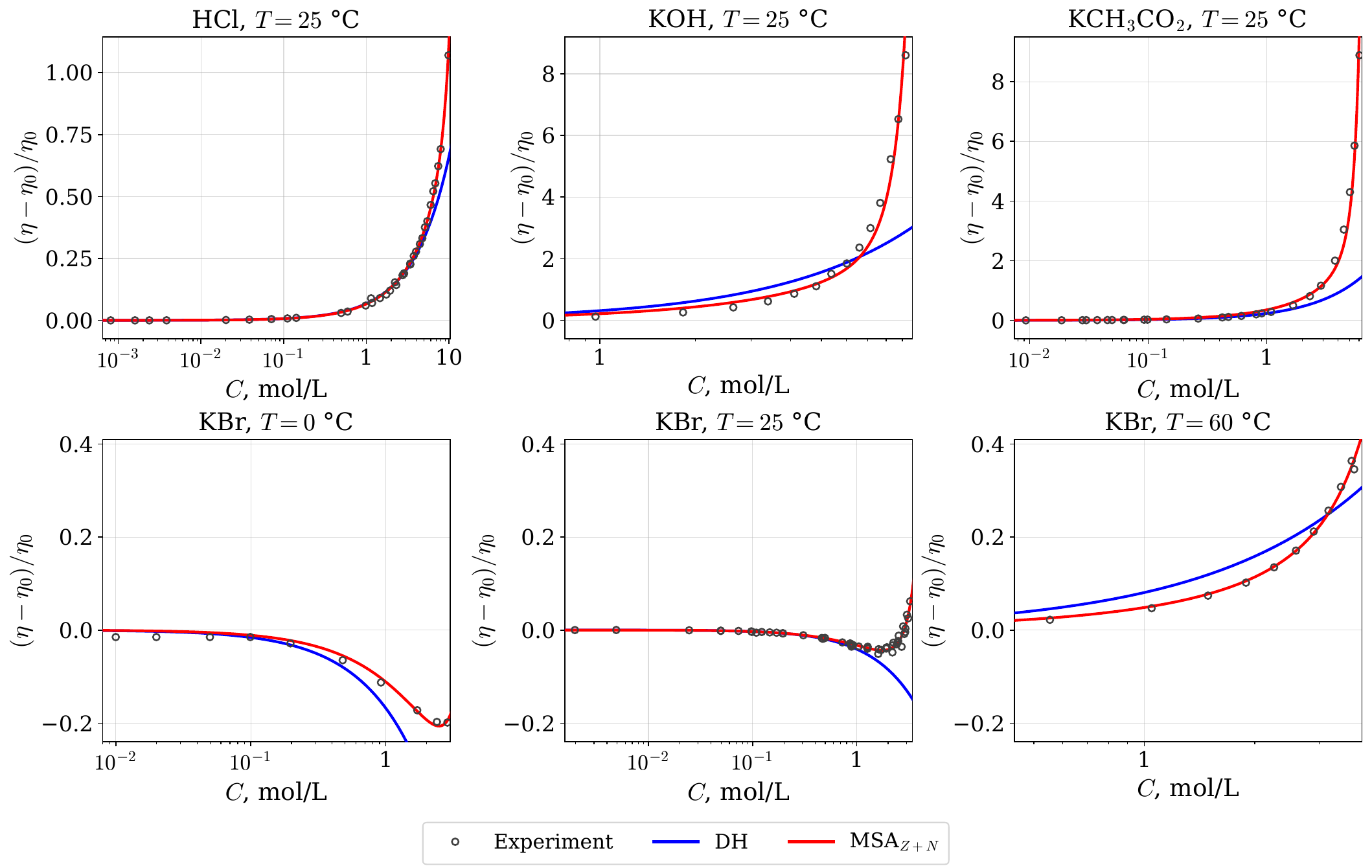}
  \caption{Representative comparison of experimental relative-viscosity increments with the Debye-H\"uckel approximation and the hybrid \(\mathrm{MSA}_{Z+N}\) model. The panels show HCl, KOH, potassium acetate, and the temperature evolution of KBr. Experimental data are taken from Refs.~\cite{Laliberte2007,Isono1984,GoldsackFranchetto1978,Nishikata1981HCl,Sipos2000MOH,Hodges2023KOH,Banipal2008Acetates}.}
  \label{fig:representative_fits}
\end{figure}

Figure~\ref{fig:representative_fits} compares representative concentration dependences. At low concentration the DH and MSA curves are close, as they must be because they share the same Falkenhagen limit. Their predictions separate only when finite-size correlations become appreciable. HCl shows a rapid high-concentration rise of the relative viscosity, while KOH and potassium acetate display an even stronger upturn. In each case the hybrid expression follows the experimental curvature over a concentration range where the Debye-H\"uckel extrapolation underestimates the viscosity. KBr provides an especially useful test because its concentration dependence changes qualitatively with temperature. At \(0\) and \(25\,^{\circ}{\rm C}\), the fitted local coefficient is negative and the viscosity first decreases below that of pure water before turning upward at higher concentration. At \(60\,^{\circ}{\rm C}\), the local term is positive, yet the finite-size MSA contribution is still required to reproduce the observed high-concentration curvature.

\begin{figure}[t]
  \centering
  \includegraphics[width=0.78\linewidth]{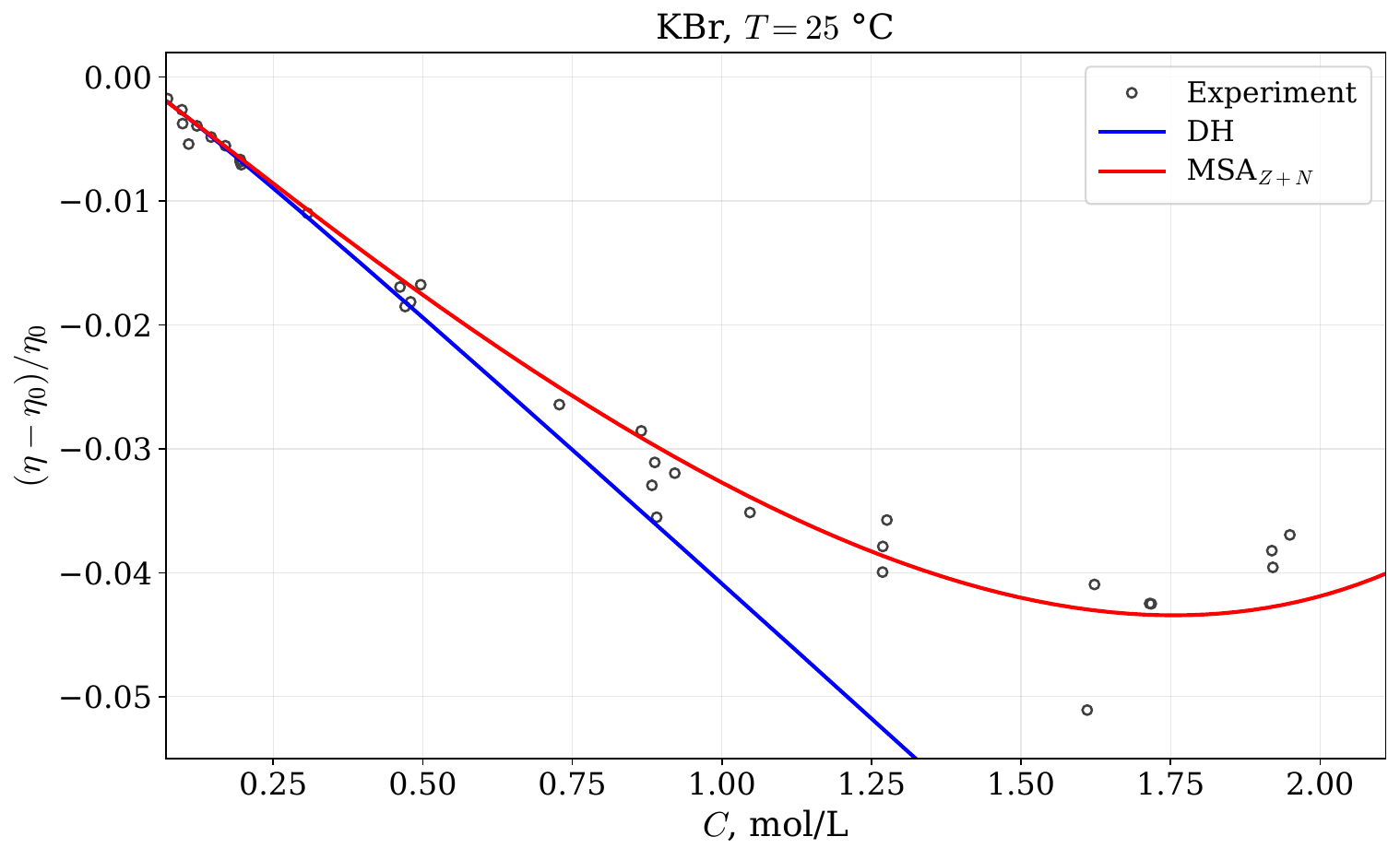}
  \caption{Rheological crossover for KBr at \(25\,^{\circ}{\rm C}\). The Debye-H\"uckel continuation follows the negative local trend and misses both the viscosity minimum and the subsequent high-concentration upturn. The hybrid \(\mathrm{MSA}_{Z+N}\) model reproduces the turnaround as the finite-core and neutral-density contributions increase. Experimental data are from Isono~\cite{Isono1984}.}
  \label{fig:KBr_zoom}
\end{figure}

Figure~\ref{fig:KBr_zoom} shows the viscosity minimum of KBr at $25\,^{\circ}{\rm C}$. In the fitted model the negative residual term favors a decrease in viscosity. The continuation of the dilute Debye-H\"uckel fit does not reproduce the subsequent upturn. The hybrid MSA curve turns upward as finite-core and neutral-density correlations contribute more strongly, broadly consistent with the observations despite appreciable scatter at the highest concentrations. The minimum thus results from competition between the residual linear term and the nonlinear correlation terms in Eq.~\eqref{eq:hybrid_MSA_numerics}. These terms are model contributions, not separately measured microscopic stresses.

Within the present two-parameter interpolation, the available data can be described without an additional independent fitting coefficient for cross-coupling mechanisms. This is a statement about the adequacy of the fit, not evidence that microscopic stress cross-correlations are small. Their effects can contribute to the residual local coefficient or to the effective structural response.

\begin{figure}[t]
  \centering
  \includegraphics[width=0.98\linewidth]{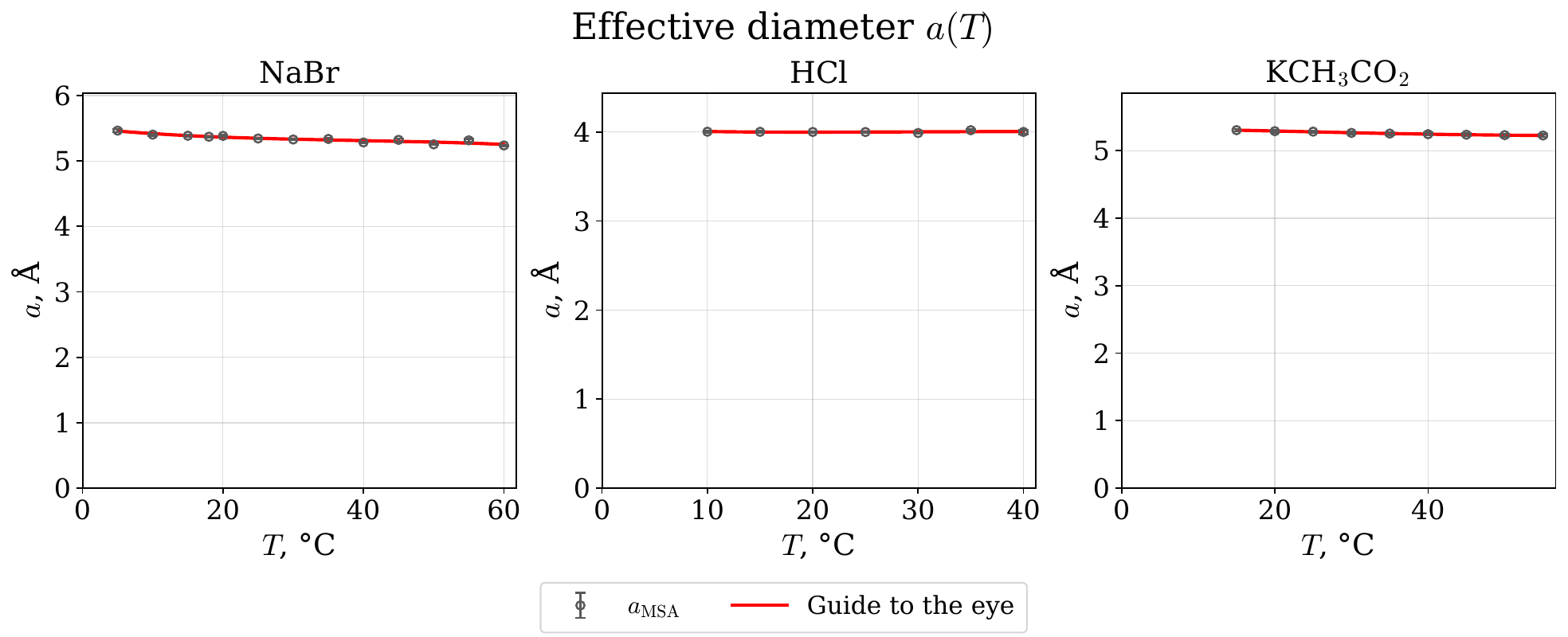}
  \caption{Temperature dependence of the effective MSA diameter extracted from viscosity fits for NaBr, HCl, and potassium acetate (KCH$_3$CO$_2$). Solid lines are smoothed guides to the eye only, not physical temperature-law fits. The temperature dependence is salt-specific: a weak decrease for NaBr, an approximately constant diameter for HCl, and a small, smooth decrease for potassium acetate. Experimental viscosity data are from Refs.~\cite{Laliberte2007,Isono1984,GoldsackFranchetto1978,Nishikata1981HCl}.}
  \label{fig:a_temperature}
\end{figure}

We also examined the temperature dependence of the fitted diameter. We deliberately allow \(a\) to vary with temperature rather than imposing a temperature-independent hard-core value. For NaBr the fitted diameter decreases weakly with temperature, whereas HCl is nearly temperature independent and potassium acetate shows a small, smooth decrease, Fig.~\ref{fig:a_temperature}. The smooth lines are guides to the eye, drawn only over the measured temperature intervals. They are not fits to a physical temperature law. The parameter \(a\) should not be identified with a bare crystallographic diameter. In the present coarse-grained mapping, $a$ is an effective structural parameter that absorbs short-range physics not resolved by the RPM, as well as possible deficiencies of the structural and concentration mapping. The salt-dependent residual trends do not support a universal temperature dependence of the effective structural diameter.

The complete temperature series for $a$, including systems with insufficient coverage for smoothing, are shown in Supplementary Sec.~S1 (even-numbered Figs.~S2-S44). The corresponding values at $25\,^{\circ}{\rm C}$ appear in Table~\ref{tab:aggregate}.

The fitted residual coefficient $B_C$ also varies with temperature. We use an empirical exponential-saturation function, where $B_{C,0}\equiv B_C(0\,^\circ\mathrm{C})$ is the model value at the reference temperature (an extrapolation if $0\,^\circ\mathrm{C}$ lies outside the measured interval) and $B_{C,\infty}$ is the extrapolated high-temperature plateau,
\begin{equation}
  B_C(T_C) = B_{C,\infty} + (B_{C,0} - B_{C,\infty})\,
           \exp\!\left(-\frac{T_C}{\tau}\right),
  \label{eq:B_temperature_fit}
\end{equation}
where $T_C$ is the numerical temperature in degrees Celsius, $\tau>0$ is an empirical temperature scale in kelvin (numerically identical to a Celsius temperature difference). Both $B_{C,0}$ and $B_{C,\infty}$ have units L/mol. Equation~\eqref{eq:B_temperature_fit} is used only as a compact empirical representation of the observed temperature trend. The fitted high-temperature limit and empirical temperature scale need not correspond to any microscopic relaxation mechanism.

\begin{table}[t]
  \centering
  \caption{Exponential-saturation parameters for the residual Jones-Dole coefficient, Eq.~\eqref{eq:B_temperature_fit}. Here $B_{C,0}$ is the fitted model value at $0\,^{\circ}{\rm C}$, which may be extrapolated beyond the measured temperature range. $B_{C,\infty}$ is the extrapolated high-temperature value, and $\tau$ is a temperature interval. $R_B^2$ describes the agreement with the temperature series. No temperature fit is reported for KOH.}
  \label{tab:temperature_fits}
  \scriptsize
  \setlength{\tabcolsep}{3.0pt}
  \renewcommand{\arraystretch}{0.92}
    \begin{tabular}{lcccc}
    \toprule
    Electrolyte & $B_{C,0}$ (L/mol) & $\tau$ (K) & $B_{C,\infty}$ (L/mol) & $R_B^2$ \\
    \midrule
    \multicolumn{5}{l}{\textit{Alkali halides}} \\
    NaF & 0.160 & 47 & 0.231 & 0.8401 \\
    NaCl & 0.065 & 40 & 0.130 & 0.9090 \\
    NaBr & 0.028 & 101 & 0.229 & 0.9705 \\
    NaI & -0.155 & 11 & 0.039 & 0.9212 \\
    KCl & -0.080 & 55 & 0.102 & 0.9991 \\
    KBr & -0.121 & 76 & 0.142 & 0.9838 \\
    KI & -0.201 & 29 & 0.004 & 0.9694 \\
    LiCl & 0.143 & 11 & 0.191 & 0.4192 \\
    \midrule
    \multicolumn{5}{l}{\textit{Polyatomic-ion salts}} \\
    NH$_4$Cl & -0.075 & 46 & 0.066 & 0.9984 \\
    NH$_4$NO$_3$ & -0.058 & 371 & 0.572 & 0.9951 \\
    KNO$_3$ & -0.126 & 66 & 0.163 & 0.9923 \\
    NaNO$_3$ & 0.052 & 63 & 0.206 & 0.9461 \\
    KCHO$_2$ & 0.021 & 17 & 0.134 & 0.7176 \\
    KCH$_3$CO$_2$ & 2.523 & 3 & 0.344 & 0.2744 \\
    \midrule
    \multicolumn{5}{l}{\textit{Grotthuss-active systems}} \\
    HCl & 0.016 & 30 & 0.099 & 0.9860 \\
    LiOH & 0.396 & 1000 & -1.596 & 0.3919 \\
    KOH & \textemdash & \textemdash & \textemdash & \textemdash \\
    NaOH & 0.347 & 1000 & 2.188 & 0.2636 \\
    \bottomrule
  \end{tabular}
\end{table}
\FloatBarrier

Table~\ref{tab:temperature_fits} summarizes the exponential-saturation parameters of the local coefficient. Several structural lengths vary only weakly with temperature, whereas the local coefficient spans positive and negative values and displays stronger chemical specificity. The exponential-saturation representation describes clear rising trends for KCl, KBr, KI, NH$_4$Cl, NH$_4$NO$_3$, KNO$_3$, NaNO$_3$, NaBr, and HCl. It remains a descriptive temperature fit rather than a microscopic activation law.

Not all systems resolve both plateaus within the available temperature window. For LiOH and NaOH, the fitted $\tau$ reaches the imposed upper bound of $1000$ K (a temperature interval). In these cases the data constrain only the local trend over the measured interval, while $B_{C,\infty}$ remains an extrapolated parameter and should not be assigned microscopic significance. LiCl, LiOH, NaOH, and potassium acetate show substantial scatter relative to the fitted temperature variation. Even when the empirical $R_B^2$ is high, a plateau outside the measured range is not independently established. Additional high-precision measurements at closely spaced temperatures would help distinguish a reproducible local trend from sensitivity to the concentration window and the retained density approximation.

\begin{figure}[t]
  \centering
  \includegraphics[width=0.98\linewidth]{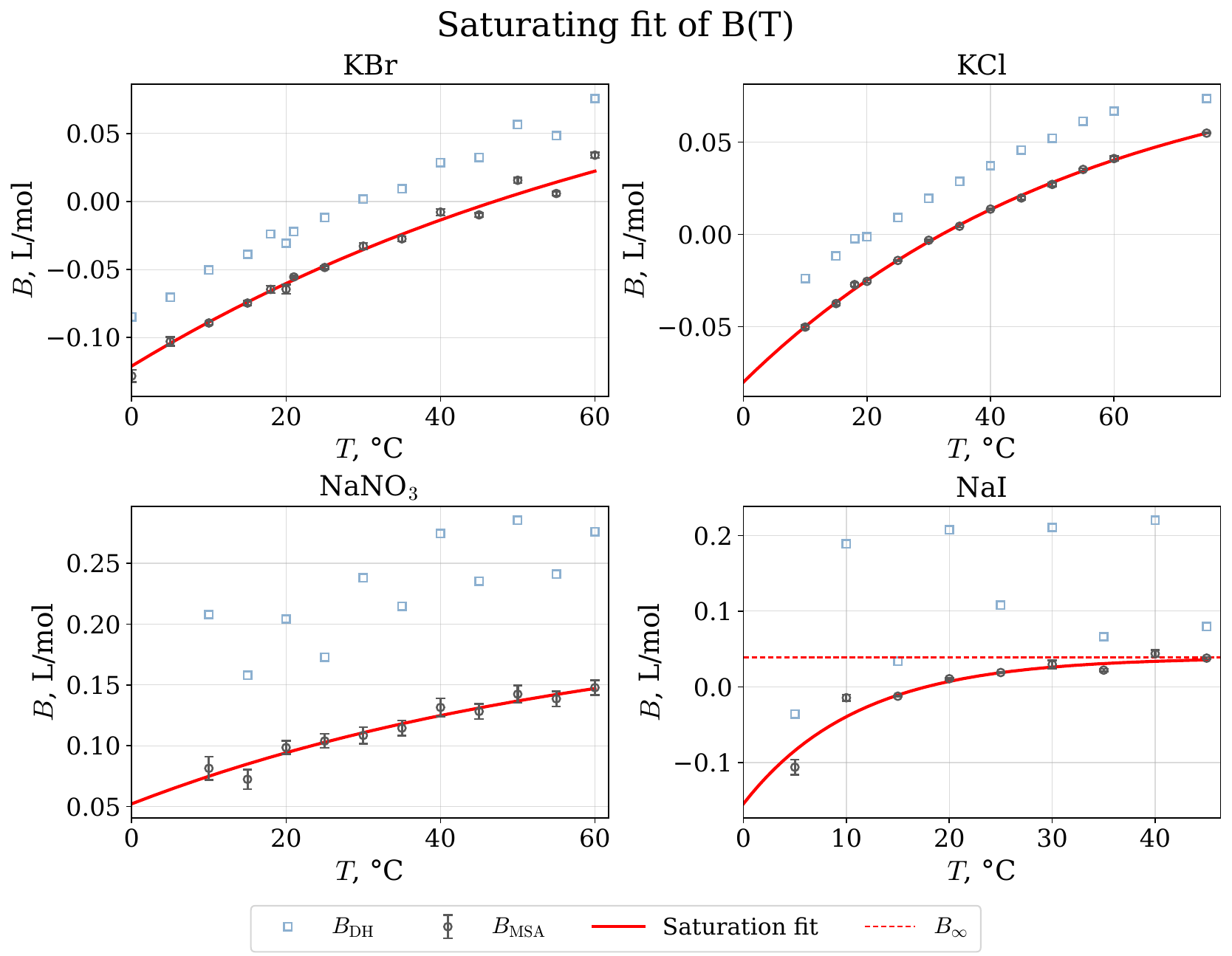}
  \caption{Representative temperature dependences of the residual Jones-Dole coefficient for KBr, KCl, NaNO$_3$, and NaI. Open squares denote $B_C^{\rm DH}$ obtained after subtraction of the Debye-H\"uckel correlation contribution over the MSA fitting range. Circles denote $B_C^{\rm MSA}$ after explicit subtraction of the finite-size MSA charge and number channels. Solid lines are fits of $B_C^{\rm MSA}(T)$ to the exponential-saturation model in Eq.~\eqref{eq:B_temperature_fit}. The panels illustrate a sign-changing rise for KBr, a smooth sign-changing rise for KCl, a rising local coefficient for NaNO$_3$, and behavior consistent with saturation for NaI. The dashed horizontal line marks its fitted asymptote $B_{C,\infty}$. Labels $B$, $B_{\rm DH}$, and $B_{\rm MSA}$ inside the panels denote $B_C$, $B_C^{\rm DH}$, and $B_C^{\rm MSA}$, respectively.}
  \label{fig:B_temperature}
\end{figure}

Figure~\ref{fig:B_temperature} shows four representative cases. KBr exhibits an increase of $B_C$ with temperature and a change of sign. KCl also changes sign, while NaNO$_3$ shows a rising local coefficient. The NaI data are consistent with saturation over the measured interval extending to $45\,^{\circ}{\rm C}$. The fitted empirical temperature scale is about $11$ K. The open squares show the coefficient obtained after subtracting only the Debye-H\"uckel correlation contribution over the same concentration range, whereas the circles show the residual coefficient after the finite-size MSA charge and number channels have been removed explicitly. The systematic difference between these two estimates shows, within the present decomposition, that a coefficient obtained without an explicit finite-concentration correlation term can absorb part of the nonlinear response. Individual $B_C(T)$ datasets and exponential-saturation fits for the full electrolyte set are collected in Supplementary Sec.~S1 (even-numbered Figs.~S2-S44).

\section{Discussion and limits of the reduction}
\label{sec:discussion}

The dilute Falkenhagen contribution and the regular coefficient in Eq.~\eqref{eq:JD_intro} belong to different concentration orders. In the phenomenological model of Appendix~\ref{app:variational_full}, the solvent-network sector describes a change in a relaxation channel already present in pure water. Its contribution relative to pure water may have either sign. The uncoupled solvation-shell sector instead adds a nonnegative viscosity increment. A negative regular coefficient is therefore compatible with positive total dissipation. The individual contributions are not determined by the viscosity fits. The concentration orders of these terms and their couplings are discussed in Appendix~\ref{app:local_power}.

The part of the ion-water stress cross-correlations identified by Kumar and Bagchi~\cite{KumarBagchi2023} that contributes at linear order in concentration may be absorbed into the fitted $B_C$, which represents only the net residual response. Moreover, shell, network, and hydrodynamic terms can count overlapping solvent degrees of freedom unless a microscopic projection is specified. The local Rayleighian is therefore a phenomenological description of possible relaxation channels, not a decomposition of measured molecular stresses.

The sign of the residual coefficient should therefore not be identified one-to-one with a microscopic "structure-making" or "structure-breaking" mechanism. Although Jones--Dole coefficients are often discussed in these terms~\cite{ChialvoCrisalle2021,Gregory2022}, the fitted $B_C$ is an aggregate derivative of the unresolved local contribution to the viscosity. In particular, a negative value may result from a reduction or acceleration of a relaxation channel already present in pure water rather than from a negative dissipative contribution. The broad spectrum of solvent relaxation processes observed in water provides a natural microscopic context for such a renormalization~\cite{Schulz2020Water}.

In the aggregate comparison, where the DH and MSA fits are evaluated over the same concentration range for each electrolyte, $R_w^2$ for NaF is $0.9855$ with DH and $0.9978$ with MSA. For KBr the corresponding values are $0.6441$ and $0.9725$ (Table~\ref{tab:aggregate}). Figure~\ref{fig:KBr_zoom} illustrates a different comparison at $25\,^{\circ}{\rm C}$: the dilute-range DH fit is continued to higher concentrations and keeps decreasing beyond the measured viscosity minimum, whereas the MSA curve turns upward. A relatively good DH fit can arise because the fitted linear term $B_C C_{\rm s}$ partly compensates for deviations from the dilute correlation contribution over the measured concentration interval. It does not imply that $\kappa a$ remains small. Conversely, the MSA fit has an extra degree of freedom. A comparison with independent high-concentration data or a parameter-identifiability analysis would be needed to establish the precision with which $a$ is determined. Neither conclusion follows from $R_w^2$ alone.

The temperature trends are also system dependent. The fitted values show a weak decrease of $a$ for NaBr, an approximately temperature-independent result for HCl, and a small decrease for potassium acetate. The empirical exponential-saturation representation of $B_C(T)$ is a compact interpolation of the observed trends and is not derived from a molecular activation process. The fitted $B_{C,\infty}$ is particularly uncertain when the empirical temperature scale $\tau$ reaches the upper bound used in optimization. The quantity $R_B^2$ in Table~\ref{tab:temperature_fits} is the coefficient of determination for the empirical temperature series of $B_C$. Its value alone does not establish a high-temperature plateau.

The structural and kinetic approximations have different limitations. The RPM represents chemically different ions by equal-sized charged spheres in a dielectric continuum. Hydration, nonsphericity, association, solvent compressibility, and explicit proton-transfer mechanisms are absent. Concentration-dependent dielectric response is also neglected in the present reduction. At the highest concentrations, additional uncertainty arises from converting molality to molarity using the pure-water density and from applying the effective RPM mapping at large packing fractions. The fitted diameter may therefore absorb part of these modeling approximations in addition to unresolved short-range structure. The MSA charge-number decomposition holds for this closure with equal mobilities. For unequal mobilities, the charge-channel scale $D_{\rm eff}^{\rm DH}$ is fixed by the dilute limit, while the use of $D_H$ in the number channel is a modeling assumption at finite concentration. Correlated mobilities and hydrodynamic interactions can modify both the absolute viscosity and the apparent concentration crossover~\cite{ContrerasNagele2012,DufrecheTurq2005}. Our calculations therefore test a minimal coarse-grained description of the concentration dependence, rather than a parameter-free microscopic theory of concentrated aqueous electrolytes.

\section{Conclusions}
\label{sec:conclusions}

The shear-induced distortion of multicomponent concentration correlations can be written in terms of two coupled matrix equations for $\mathbf U(q)$ and $\mathbf V(q)$, expressed in terms of the equilibrium correlation structure and the Onsager mobility matrix. The Debye-H\"uckel limit gives the Falkenhagen contribution and makes the nonanalytic dilute term explicit. The local Rayleighian construction, developed separately in the appendices, provides one phenomenological representation of solvation-shell and solvent-network relaxation. In the present comparison those local processes are represented by a single residual coefficient. Their individual magnitudes have not been determined.

For the equal-size restricted primitive model, MSA separates charge and neutral-density correlation channels when ionic mobilities are equal. The variable $\kappa a$ characterizes finite-core corrections to the charge sector, while the neutral channel gives a regular contribution that begins at order $c^2$ and becomes increasingly relevant at higher concentration. The charge-channel prescription preserves the exact dilute Debye-H\"uckel limit for unequal diffusivities. The use of $D_H$ in the number channel at finite concentration is a modeling assumption. The resulting two-parameter interpolation is not a complete finite-concentration kinetic solution.

Comparison with published viscosities for aqueous 1:1 electrolytes shows that the reduced model describes concentration-dependent curvature, including nonmonotonic behavior and high-concentration upturns, substantially better than a continuation of the dilute expression. Within the reduced description, such behavior results from the competition between the residual linear contribution and the nonlinear finite-core and neutral-density correlation terms. The fitted $B_C$ is strongly electrolyte dependent, while $a$ is an effective structural parameter of the RPM mapping rather than an independently measured ionic diameter. Neither the fit nor its accuracy establishes that molecular cross-correlations or local couplings are small. The usefulness of the formulation is that its equilibrium structural input and its kinetic assumptions can be modified separately, allowing systematic tests of their respective roles in electrolyte rheology.

\textbf{Acknowledgements.}
Numerical calculations were performed using the computational resources of the high-performance computing facilities at HSE University. The article was prepared within the framework of the project 'Mirror Laboratories' HSE University.

\textbf{Data availability.}
The experimental datasets used for the comparisons were taken from the cited publications and compilations. The numerical fits and the corresponding tabulated parameters are documented in the accompanying Supplementary Material.

\section*{SUPPLEMENTARY MATERIAL}
The accompanying Supplementary Material contains concentration-dependent fit panels, individual temperature dependences of $a$ and $B_C$, and per-isotherm parameter tables for the retained datasets.

\appendix

\section{Constrained Rayleighian and local relaxation variables}
\label{app:variational_full}

The variational problem is formulated in the frame of an incompressible solvent. The solute fluxes $\mathbf w_a$ are relative to its velocity $\mathbf v$ and satisfy Eq.~\eqref{eq:main_continuity}. The density variables coexist with symmetric traceless tensors $Q^{(a)}_{ij}$ and $W_{ij}$, describing effective solvation-shell and water-network deformations. The rate of deformation is $D_{ij}=(\partial_i v_j+\partial_j v_i)/2$, with $D_{kk}=0$. The tensorial internal variables are dimensionless.

The water-network variable is motivated by earlier studies of the elasticity of spatial hydrogen-bond networks. Gaiduk and Rodnikova characterized this elasticity using librational relaxation, while Rodnikova and co-workers examined its relation to liquid structure and compressibility~\cite{Gaiduk1999LibrationalElasticityHBNetwork,Rodnikova2003ElasticitySpatialHBNetwork}. Kiselev and co-workers studied network elasticity in water-tert-butanol mixtures and calculated the shear modulus of the hydrogen-bond network by molecular dynamics~\cite{Kiselev2003HBNetworkElasticityTBA,Kiselev2004HBNetworkShearModulus}. These studies motivate an effective water-network degree of freedom but do not establish a separate shear-relaxation mode for electrolyte solutions. The tensor $W_{ij}$ and its coefficients are used here phenomenologically.

We use a linearized material rate $\dot Q_{ij}^{(a)}=\partial_t Q_{ij}^{(a)}+\mathbf v\cdot\grad Q_{ij}^{(a)}$ (and analogously for $W_{ij}$). Objective-rate corrections are beyond the retained linear shear response. In the uncoupled quadratic model $A_a>0$ and $G>0$. The coefficients $A_a$ have units of energy per solute particle, $G$ is a modulus (energy per volume), $\zeta_a$ has units energy times time per particle, and $\zeta$ has units viscosity. The coefficients $\alpha_a$ and $\alpha$ are dimensionless shear-coupling coefficients, since both the material rates of the dimensionless internal variables and $D_{ij}$ have units of inverse time.

The free energy consists of the equilibrium liquid part and local quadratic terms,
\begin{equation}
 \mathcal F=\mathcal F_{\rm liq}[\{c_a\}]+\int\dd\mathbf r\left[\frac12\sum_a c_a A_a Q^{(a)}_{ij}Q^{(a)}_{ij}+\frac12G(\{c_a\})W_{ij}W_{ij}+f_{\rm coupl}\right].
 \label{eq:Ftotal}
\end{equation}
Here $\mathcal F_{\rm liq}$ contains ideal entropy and excess ionic correlations. In particular, for its quadratic concentration variation,
\begin{equation}
 C_{ab}(q)=\frac{\delta_{ab}}{\bar c_a}-c_{ab}(q),\qquad \mathbf S(q)=\mathbf C^{-1}(q).
 \label{eq:C_direct}
\end{equation}
The local free energy defines molecular fields $H^{(a)}_{ij}=c_a A_a Q^{(a)}_{ij}$ and $H_{ij}=G W_{ij}$ in the uncoupled quadratic approximation, with $\mu_a^{\rm ex}$ denoting the excess contribution to the solute chemical potential. A term $f_{\rm coupl}=\sum_a c_a\gamma_a Q^{(a)}_{ij}W_{ij}$, with $\gamma_a$ an energy per particle, is symmetry allowed. For positive $A_a$ and $G$, stability of this coupled quadratic free energy requires $G-\sum_a c_a\gamma_a^2/A_a>0$ at the reference state. Such couplings modify the local relaxation matrix. The independent-mode formulas below therefore apply only to the uncoupled approximation.

The internal rates $R^{(a)}_{ij}$ and $R_{ij}$ are independent variational variables constrained to $\dot Q^{(a)}_{ij}$ and $\dot W_{ij}$, respectively. The Rayleighian is
\begin{equation}
 \mathcal R=\dot{\mathcal F}+\Phi_{\rm diff}+\Phi_\infty+\Phi_{\rm shell}+\Phi_{\rm HB}+\Phi_{\rm hyd}+\Phi_{\rm constr},
 \label{eq:R_total}
\end{equation}
with the diffusion and local dissipation functions
\begin{align}
 \Phi_{\rm diff}&=\frac12\int\dd\mathbf r\dd\mathbf r'\;w_{ai}(\mathbf r)\mathcal M^{-1}_{ai,bj}(\mathbf r,\mathbf r')w_{bj}(\mathbf r'),\nonumber\\
 \Phi_{\rm shell}&=\frac12\sum_a\int\dd\mathbf r\;c_a\zeta_a\bigl(R^{(a)}_{ij}-\alpha_aD_{ij}\bigr)^2,\nonumber\\
 \Phi_{\rm HB}&=\frac12\int\dd\mathbf r\;\zeta\bigl(R_{ij}-\alpha D_{ij}\bigr)^2,\nonumber\\
 \Phi_\infty+\Phi_{\rm hyd}&=\int\dd\mathbf r\;(\eta_\infty+\eta_{\rm hyd})D_{ij}D_{ij}.
 \label{eq:appendix_dissipation_compact}
\end{align}
The mobility operator $\mathcal M$ is positive definite on the allowed flux subspace, and $\zeta_a,\zeta>0$. Here $\eta_\infty$ denotes the instantaneous solvent viscosity and $\eta_{\rm hyd}$ an effective excess hydrodynamic stresslet term. Both may depend on composition. This positivity does not establish independence of the modeled physical sectors. If the microscopic fields overlap, their cross friction terms must be included before the modes can be assigned distinct contributions.

To show the variation, we impose the continuity equation, incompressibility and the definition of the rate-of-deformation tensor with multipliers $\lambda_a,p,\Sigma_{ij}$. The two internal rates can be varied independently by adding multipliers $\Pi^{(a)}_{ij},\Pi_{ij}$ for the constraints $R_{ij}^{(a)}=\dot Q^{(a)}_{ij}$ and $R_{ij}=\dot W_{ij}$. In schematic notation, the required constrained term is
\begin{align}
 \Phi_{\rm constr}&=\int\dd\mathbf r\left\{\lambda_a\bigl[\partial_t c_a+\partial_i(c_a v_i+w_{ai})\bigr]-p\partial_i v_i\right.\nonumber\\
 &\quad\left.-\Sigma_{ij}\left[D_{ij}-\tfrac12(\partial_i v_j+\partial_j v_i)\right]
 +\Pi^{(a)}_{ij}(R_{ij}^{(a)}-\dot Q_{ij}^{(a)})+\Pi_{ij}(R_{ij}-\dot W_{ij})\right\}.
 \label{eq:constraints}
\end{align}
Varying the concentration rate gives $\lambda_a=-\mu_a$. Variation with respect to the relative flux yields
\begin{equation}
  w_{ai}(\mathbf r)=-\int\dd\mathbf r'\,\mathcal M_{ai,bj}(\mathbf r,\mathbf r')\partial'_j\mu_b(\mathbf r'),
  \label{eq:w_solution}
\end{equation}
which reduces to $\mathbf w_a=-L_{ab}\grad\mu_b$ for local isotropic $\mathcal M$. For the internal rates the multipliers coincide with their molecular fields, $\Pi^{(a)}_{ij}=H^{(a)}_{ij}$ and $\Pi_{ij}=H_{ij}$, so that
\begin{equation}
 \dot Q^{(a)}_{ij}=\alpha_a D_{ij}-\frac{Q^{(a)}_{ij}}{\tau_a},\quad \tau_a=\frac{\zeta_a}{A_a},\qquad
 \dot W_{ij}=\alpha D_{ij}-\frac{W_{ij}}{\tau},\quad \tau=\frac{\zeta}{G}.
 \label{eq:appendix_local_relaxation}
\end{equation}
The reversible constraint multipliers and the variation with respect to $D_{ij}$ then give the symmetric deviatoric stress
\begin{equation}
 \Sigma_{ij}=2(\eta_\infty+\eta_{\rm hyd})D_{ij}+\sum_a\alpha_a c_a A_a Q^{(a)}_{ij}+\alpha G W_{ij}.
 \label{eq:Sigma_final}
\end{equation}
Finally, variation with respect to $\mathbf v$ gives the generalized Stokes equation
\begin{equation}
  -\grad p+\grad\cdot\boldsymbol\Sigma-\sum_a c_a\grad\mu_a=0.
  \label{eq:Stokes_general}
\end{equation}
The gradient part of the last force density can be absorbed into the pressure. Its ideal contribution is explicitly projected out in Sec.~\ref{sec:corr}. The excess configurational force retains a transverse response after averaging over shear-distorted concentration fluctuations.

In steady weak shear the independent quadratic modes give
\begin{equation}
 \Delta\eta_{\rm shell}=\frac12\sum_a\bar c_a\zeta_a\alpha_a^2,\qquad
 \eta_{\rm HB}=\frac12\alpha^2G\tau,\qquad
 \Delta\eta_{\rm HB-ren}=\eta_{\rm HB}(\{c_a\})-\eta_{\rm HB}(\{0\}).
 \label{eq:appendix_static_local}
\end{equation}
Here $\eta_{\rm HB}$ is the water-network relaxation viscosity, $\Delta\eta_{\rm HB-ren}$ is its change on adding solute, and $\Delta\eta_{\rm shell}$ is the shell contribution. The shell contribution is nonnegative in this model, while the derivative of the solvent-network contribution with respect to ionic concentration can have either sign. A negative regular Jones-Dole coefficient is therefore compatible with a positive total dissipation. Neither statement identifies the molecular origin of $B_C$ without independent measurements of the relaxation modes.

\section{Transverse projection and angular averages}
\label{app:angular_averages}

The response at wave vector $\mathbf k$ is projected with $P_{ij}^{\perp}(\mathbf k)=\delta_{ij}-k_i k_j/k^2$. The angular integrals are taken only after the expansion of $\mathbf S^{(1)}(\mathbf k-\mathbf q,\mathbf q)$ and the thermodynamic force to order $k^2$. For an isotropic equilibrium liquid, writing $\widehat q_i=q_i/q$, the needed normalized angular averages include
\begin{equation}
  \langle\widehat q_i\widehat q_j\rangle_{\Omega}=\frac{\delta_{ij}}{3},\qquad
  \langle\widehat q_i\widehat q_j\widehat q_k\widehat q_l\rangle_{\Omega}=
  \frac{\delta_{ij}\delta_{kl}+\delta_{ik}\delta_{jl}+\delta_{il}\delta_{jk}}{15}.
  \label{eq:angular_second_fourth}
\end{equation}
For a sixth-order product the average is the sum of the fifteen inequivalent products of three Kronecker symbols divided by $105$. These identities eliminate odd angular tensors and fix the transverse and longitudinal contributions without choosing a special direction for the velocity. For example, if $\mathbf k$ is along the third axis and $\bar{\mathbf v}$ along the first, then
\begin{equation}
 \langle\widehat q_1^2\widehat q_3^2\rangle_\Omega=\frac1{15},\qquad
 \langle\widehat q_1^2\widehat q_3^4\rangle_\Omega=\frac1{35}.
 \label{eq:angular_specific}
\end{equation}
The $q^4$ weight and the relative $2/5$ multiplier of the second radial matrix in Eq.~\eqref{eq:eta_corr_UV} arise from the angular contraction of the $O(k^2)$ covariance response with the transverse configurational force. The same operation applied to the ideal-osmotic force gives zero because it is proportional to $\mathbf k$. We retain the radial matrix equations in the main text. The angular identities are recorded here to make the projection convention explicit.

\section{Dilute-order bookkeeping and local coefficients}
\label{app:local_power}

The regular coefficient in the Jones-Dole expansion may include ion-induced changes of the solvent's instantaneous viscosity and pre-existing viscoelastic relaxation, as well as positive new shell or hydrodynamic channels and their local couplings. For a 1:1 salt, the corresponding dilute expansion is
\begin{equation}
 \frac{\eta-\eta_0}{\eta_0}=A\sqrt{c_{\rm s}}+B_{\rm eff}c_{\rm s}+C_{3/2}c_{\rm s}^{3/2}+C_2c_{\rm s}^2+\cdots.
 \label{eq:JD_power_counting}
\end{equation}
The coefficient $B_{\rm eff}$ can be organized schematically as
\begin{equation}
 B_{\rm eff}=B_{\rm inst}+B_{\rm HB-ren}+B_{\rm shell}+B_{\rm hyd}+B_{\rm loc\,coupl}.
 \label{eq:B_decomp}
\end{equation}
Here $B_{\rm inst}$ is the change in instantaneous solvent response, $B_{\rm HB-ren}$ the network renormalization, $B_{\rm shell}$ the new shell channel, $B_{\rm hyd}$ the hydrodynamic contribution, and $B_{\rm loc\,coupl}$ a local coupling. This is a bookkeeping identity only if the local processes have been defined without overlap. In the actual fits all terms on the right are collected in $B_C$ and are not independently extracted. In particular, the contribution to $B_{\rm eff}$ from the network sector is the salt derivative of $\alpha^2G\tau/(2\eta_0)$ at zero concentration. Its sign can differ from that of a new passive shell channel.

A local coupling $c_a\gamma_aQ_{ij}^{(a)}W_{ij}$ is formally first order in ionic concentration, while a generic direct coupling involving two distinct ionic objects enters at pair order. If a transport parameter in the Debye atmosphere changes regularly with $c_{\rm s}$, its insertion into the leading $\sqrt{c_{\rm s}}$ term gives $c_{\rm s}^{3/2}$ and subsequent nonanalytic corrections. Regular short-range pair correlations start at order $c_{\rm s}^2$, as shown explicitly in Appendix~\ref{app:binary_short_range}. If such pair correlations have already been included in an MSA or other structural closure, an additional fitting term for the same pair contribution would duplicate it.

For molar concentration in mol/L, the coefficients in Eq.~\eqref{eq:JD_power_counting} transform as $A_C=A(10^3N_{\rm A})^{1/2}$, $B_C=B_{\rm eff}(10^3N_{\rm A})$, $C_{3/2,C}=C_{3/2}(10^3N_{\rm A})^{3/2}$, and $C_{2,C}=C_2(10^3N_{\rm A})^2$. These equalities apply to the corresponding low-concentration coefficients. The fitted residual $B_C$ in a finite-concentration MSA interpolation also depends on the structural approximation and fitting interval.

\section{Direct solution of the \texorpdfstring{$\mathbf U$-$\mathbf V$}{U-V} Sylvester equations for a binary Debye-H\"uckel electrolyte}
\label{app:sylvester_electrolytes}

This appendix gives the explicit matrix solution of Eqs.~\eqref{eq:Ucorr} and \eqref{eq:Vcorr} used in Sec.~\ref{sec:DH}. We keep the same auxiliary matrices $\mathbf U$ and $\mathbf V$ as in the general theory in order to avoid introducing an equivalent second notation. We consider a binary electrolyte with cation valency $p>0$ and anion valency $n>0$,
\begin{equation}
  \mathbf z=\begin{pmatrix}p\\-n\end{pmatrix},
  \qquad
  \mathbf X=\operatorname{diag}(\bar c_+,\bar c_-),
  \qquad
  p\bar c_+=n\bar c_-.
  \label{eq:app_z_X}
\end{equation}
The Debye-H\"uckel direct-correlation matrix is
\begin{equation}
  \mathbf c(q)=-\frac{\gamma}{q^2}\mathbf z\mathbf z^T,
  \qquad
  \gamma=4\pi\ell_B.
  \label{eq:app_c_DH}
\end{equation}
Therefore
\begin{equation}
  \mathbf C(q)=\mathbf X^{-1}+\frac{\gamma}{q^2}\mathbf z\mathbf z^T,
  \qquad
  \mathbf S(q)=\mathbf X-\frac{\gamma}{q^2+\kappa^2}(\mathbf X\mathbf z)(\mathbf X\mathbf z)^T,
  \label{eq:app_C_S_DH}
\end{equation}
with
\begin{equation}
  \kappa^2=\gamma\mathbf z^T\mathbf X\mathbf z
  =\gamma(p^2\bar c_+ + n^2\bar c_-).
  \label{eq:app_kappa}
\end{equation}
For a salt concentration $c_{\rm s}$ defined by $\bar c_+=nc_{\rm s}$ and $\bar c_-=pc_{\rm s}$, this becomes
\begin{equation}
  \kappa^2=4\pi\ell_Bpn(p+n)c_{\rm s}.
  \label{eq:app_kappa_cs}
\end{equation}
The Onsager mobility matrix is taken diagonal,
\begin{equation}
  \mathbf L=\operatorname{diag}(\ell_+,\ell_-),
  \qquad
  \ell_\pm=m_\pm\bar c_\pm=\frac{D_\pm\bar c_\pm}{\kb T}.
  \label{eq:app_L_diag}
\end{equation}

Differentiating Eq.~\eqref{eq:app_C_S_DH} with respect to the scalar wave number $q$ gives
\begin{equation}
  \mathbf C'(q)=-\frac{2\gamma}{q^3}\mathbf z\mathbf z^T,
  \qquad
  \mathbf S'(q)=\frac{2\gamma q}{(q^2+\kappa^2)^2}\mathbf g\mathbf g^T,
  \qquad
  \mathbf S''(q)=\frac{2\gamma(\kappa^2-3q^2)}{(q^2+\kappa^2)^3}\mathbf g\mathbf g^T,
  \label{eq:app_derivatives}
\end{equation}
where
\begin{equation}
  \mathbf g=\mathbf X\mathbf z=\begin{pmatrix}p\bar c_+\\-n\bar c_-\end{pmatrix}.
  \label{eq:app_u_def}
\end{equation}

For the Debye-H\"uckel input, the relaxation matrix of Eq.~\eqref{eq:Omega_q} is
\begin{equation}
  \boldsymbol\Omega(q)=\kb T q^2\mathbf L\mathbf C(q).
  \label{eq:app_Omega_DH}
\end{equation}
It is useful to write
\begin{equation}
  \mathbf C(q)=\begin{pmatrix}A&B\\B&D\end{pmatrix},
  \label{eq:app_ABD}
\end{equation}
with
\begin{equation}
  A=\frac{1}{\bar c_+}+\frac{\gamma p^2}{q^2},
  \qquad
  B=-\frac{\gamma pn}{q^2},
  \qquad
  D=\frac{1}{\bar c_-}+\frac{\gamma n^2}{q^2}.
  \label{eq:app_ABD_entries}
\end{equation}
Then
\begin{equation}
  \boldsymbol\Omega(q)=
  \begin{pmatrix}
  a_q&b_q\\c_q&d_q
  \end{pmatrix},
  \label{eq:app_Omega_entries_matrix}
\end{equation}
where
\begin{equation}
  a_q=\kb T q^2\ell_+A,\qquad
  b_q=\kb T q^2\ell_+B,\qquad
  c_q=\kb T q^2\ell_-B,\qquad
  d_q=\kb T q^2\ell_-D.
  \label{eq:app_Omega_entries}
\end{equation}
For any $2\times2$ matrix $\mathbf Z$, define
\begin{equation}
  \operatorname{vec}\mathbf Z=(Z_{++},Z_{+-},Z_{-+},Z_{--})^T.
  \label{eq:app_vecZ}
\end{equation}
The Sylvester operator that appears in both Eqs.~\eqref{eq:Ucorr} and \eqref{eq:Vcorr} is represented by the $4\times4$ matrix
\begin{equation}
  \operatorname{vec}\!\left(\boldsymbol\Omega\mathbf Z+\mathbf Z\boldsymbol\Omega^{\mathsf T}\right)
  =\mathsf R_q\operatorname{vec}\mathbf Z,
  \label{eq:app_Rvec}
\end{equation}
where
\begin{equation}
  \mathsf R_q=
  \begin{pmatrix}
  2a_q&b_q&b_q&0\\
  c_q&a_q+d_q&0&b_q\\
  c_q&0&a_q+d_q&b_q\\
  0&c_q&c_q&2d_q
  \end{pmatrix}.
  \label{eq:app_Rmatrix}
\end{equation}
Thus a single inverse matrix $\mathsf R_q^{-1}$ solves both orders of the long-wavelength expansion.

Because $\mathbf S=\mathbf X+\mathbf X\mathbf h\mathbf X$, derivatives with respect to $q$ satisfy
\begin{equation}
  \mathbf S'(q)=\mathbf X\mathbf h'(q)\mathbf X,
  \qquad
  \mathbf S''(q)=\mathbf X\mathbf h''(q)\mathbf X.
  \label{eq:app_S_h_derivatives}
\end{equation}
Consequently, the two general Sylvester equations take the compact form
\begin{equation}
  \boldsymbol\Omega\mathbf U+\mathbf U\boldsymbol\Omega^{\mathsf T}
  =-\frac{1}{2q}\mathbf S'(q),
  \label{eq:app_U_sylv_compact}
\end{equation}
\begin{equation}
  \boldsymbol\Omega\mathbf V+\mathbf V\boldsymbol\Omega^{\mathsf T}
  =\frac{\mathbf S'(q)-q\mathbf S''(q)}{4q^3}
  -\frac{\boldsymbol\Omega'(q)}{q}\mathbf U(q).
  \label{eq:app_V_sylv_compact}
\end{equation}
Writing
\begin{equation}
  \mathbf u_U=\operatorname{vec}\mathbf U,
  \qquad \mathbf u_V=\operatorname{vec}\mathbf V,
  \label{eq:app_uv_vec}
\end{equation}
one obtains the direct solutions
\begin{equation}
  \mathbf u_U(q)=-\frac{1}{2q}\mathsf R_q^{-1}\operatorname{vec}\mathbf S'(q),
  \label{eq:app_u_vec}
\end{equation}
\begin{equation}
  \mathbf u_V(q)=\mathsf R_q^{-1}
  \operatorname{vec}\left[
  \frac{\mathbf S'(q)-q\mathbf S''(q)}{4q^3}
  -\frac{\boldsymbol\Omega'(q)}{q}\mathbf U(q)\right].
  \label{eq:app_v_vec}
\end{equation}
All quantities in Eqs.~\eqref{eq:app_u_vec} and \eqref{eq:app_v_vec} are evaluated at the same $q$.

For the Debye-H\"uckel direct-correlation matrix, define
\begin{equation}
  \mathbf t_q=\left(-\frac{\gamma p^2}{q^2},\frac{\gamma pn}{q^2},
  \frac{\gamma pn}{q^2},-\frac{\gamma n^2}{q^2}\right)^T.
  \label{eq:app_t_vec}
\end{equation}
Since $\sum_{ab}c_{ab}Z_{ab}=\mathbf t_q^T\operatorname{vec}\mathbf Z$, the general viscosity formula, Eq.~\eqref{eq:eta_corr_UV}, becomes
\begin{equation}
  \Delta\eta_{\rm corr}^{\rm DH}
  =\kb T\int_0^\infty\dd q\left[
  \frac{q^4}{6\pi^2}\mathbf t_q^T\mathbf u_U(q)
  +\frac{q^6}{15\pi^2}\mathbf t_q^T\mathbf u_V(q)
  \right].
  \label{eq:app_eta_general_UV}
\end{equation}
Equations~\eqref{eq:app_Omega_DH}-\eqref{eq:app_eta_general_UV} are a closed computational solution for arbitrary $p:n$ valency and arbitrary cation and anion diffusivities, expressed entirely in the $\mathbf U$-$\mathbf V$ notation of the main text.

The integral in Eq.~\eqref{eq:app_eta_general_UV} can be evaluated analytically. With
\begin{equation}
  \mathcal P=(p+n)(m_++m_-),
  \qquad
  \mathcal Q=m_+p+m_-n,
  \qquad
  s=\sqrt{\frac{\mathcal Q}{\mathcal P}},
  \label{eq:app_PQ_s}
\end{equation}
one obtains
\begin{equation}
  \Delta\eta_{p:n}^{\rm DH}=\frac{\kappa}{60\pi^2m_+m_-(p+n)\mathcal P^2}
  \sum_{j=0}^{3}\mathcal C_j J_j(s),
  \label{eq:app_pn_closed}
\end{equation}
where
\begin{align}
  J_0(s)&=\int_0^\infty\frac{q^2\,\dd q}{(q^2+1)^4(q^2+s^2)^2}
  =\frac{\pi(s^2+5s+8)}{32s(1+s)^5},
  \nonumber\\
  J_1(s)&=\int_0^\infty\frac{q^4\,\dd q}{(q^2+1)^4(q^2+s^2)^2}
  =\frac{\pi(s+5)}{32(1+s)^5},
  \nonumber\\
  J_2(s)&=\int_0^\infty\frac{q^6\,\dd q}{(q^2+1)^4(q^2+s^2)^2}
  =\frac{\pi(5s+1)}{32(1+s)^5},
  \nonumber\\
  J_3(s)&=\int_0^\infty\frac{q^8\,\dd q}{(q^2+1)^4(q^2+s^2)^2}
  =\frac{\pi(8s^2+5s+1)}{32(1+s)^5}.
  \label{eq:app_J_functions}
\end{align}
The four coefficients are
\begin{align}
  \mathcal C_0={}&5m_+m_-(p+n)^2(m_+p+m_-n),
  \label{eq:app_C0}\\
  \mathcal C_1={}&7m_+^3n^2p+10m_+^2m_-n^3+15m_+^2m_-n^2p
  +35m_+^2m_-np^2+9m_+^2m_-p^3
  \nonumber\\
  &+9m_+m_-^2n^3+35m_+m_-^2n^2p+15m_+m_-^2np^2
  +10m_+m_-^2p^3+7m_-^3np^2,
  \label{eq:app_C1}\\
  \mathcal C_2={}&5m_+^3n^3+6m_+^3n^2p+8m_+^2m_-n^3
  +22m_+^2m_-n^2p+20m_+^2m_-np^2+3m_+^2m_-p^3
  \nonumber\\
  &+3m_+m_-^2n^3+20m_+m_-^2n^2p+22m_+m_-^2np^2
  +8m_+m_-^2p^3+6m_-^3np^2+5m_-^3p^3,
  \label{eq:app_C2}\\
  \mathcal C_3={}&-(m_++m_-)(p+n)
  \left(m_+^2n^2+m_+m_-n^2+4m_+m_-np+m_+m_-p^2+m_-^2p^2\right).
  \label{eq:app_C3}
\end{align}
The derivation consists of reducing the denominator obtained from Eq.~\eqref{eq:app_eta_general_UV} to
\((q^2+1)^4(q^2+s^2)^2\) after scaling wave numbers by \(\kappa\), followed by the four elementary integrals in Eq.~\eqref{eq:app_J_functions}.

For equal diffusivities, $D_+=D_-=D$, the operator separates into a charge relaxation channel and a neutral salt channel. Only the charge channel enters the Coulombic configurational force, and Eq.~\eqref{eq:app_eta_general_UV} reduces to
\begin{equation}
  \Delta\eta_{\rm corr}^{\rm DH}
  =\frac{\kb T\kappa}{480\pi D}.
  \label{eq:app_equal_D_result}
\end{equation}
This result holds for arbitrary binary valencies. The valencies enter only through $\kappa$.

For a symmetric $z:z$ electrolyte, $p=n=z$ and $\bar c_+=\bar c_-=c$. Then
\begin{equation}
  \kappa^2=8\pi\ell_B z^2c.
  \label{eq:app_kappa_zz}
\end{equation}
For unequal diffusivities the closed form is
\begin{equation}
  \Delta\eta_{\rm corr}^{z:z}=\frac{\kb T\kappa}{960\pi}
  \frac{(D_++D_-)^2-4(3-2\sqrt2)(D_+-D_-)^2}
  {(D_++D_-)D_+D_-}.
  \label{eq:app_unequal_D_zz}
\end{equation}
The $1:1$ electrolyte is obtained by setting $z=1$ in Eq.~\eqref{eq:app_kappa_zz}. Equation~\eqref{eq:app_unequal_D_zz} may also be written as
\begin{equation}
  \Delta\eta_{\rm corr}^{1:1}=\frac{\kb T\kappa}{480\pi D_H}
  \left[1-4(3-2\sqrt2)\left(\frac{D_+-D_-}{D_++D_-}\right)^2\right],
  \label{eq:app_unequal_D_DH}
\end{equation}
where
\begin{equation}
  D_H=\frac{2D_+D_-}{D_++D_-}
  \label{eq:app_DHarm}
\end{equation}
is the harmonic mean diffusivity. The factor in square brackets is the correction due to dynamic charge-salt mixing. In the equal-diffusivity limit, Eqs.~\eqref{eq:app_unequal_D_zz} and \eqref{eq:app_unequal_D_DH} both reduce to Eq.~\eqref{eq:app_equal_D_result}.

\section{Correlation-induced viscosity in the MSA for the restricted primitive model}
\label{app:MSA_RPM}

This appendix derives the RPM-MSA formula used in Sec.~\ref{sec:MSA_RPM_main}. The RPM consists of two ionic species with equal hard-sphere diameter \(a\), charges \(z_+=1\), \(z_-=-1\), and equal bulk concentrations \(c\). Thus \(c=c_{\rm s}\) for the 1:1 RPM considered here. The Debye parameter is
\begin{equation}
  \kappa^2=8\pi\ell_B c.
  \label{eq:app_MSA_kappa}
\end{equation}
We focus on equal ion diffusivities, \(D_+=D_-=D\), because this is the case in which the charge and number channels decouple and the MSA correction can be displayed most transparently. The mobility of each ionic species is \(m=D/(\kb T)\).

The RPM-MSA direct-correlation matrix can be decomposed into a hard-sphere number-channel part and an electrostatic charge-channel part,
\begin{equation}
  c_{ab}^{\rm MSA}(r)=c_{\rm HS}(r)+z_a z_b c_{\rm el}^{\rm MSA}(r).
  \label{eq:app_MSA_decomp}
\end{equation}
For equal mobilities these two eigenchannels decouple in the viscosity problem. The hard-sphere number channel is short ranged and generates a regular contribution beginning at order \(c^2\), while the charge channel generates the Coulombic nonanalytic Falkenhagen term and its finite-core corrections. For the RPM, the MSA solution gives~\cite{WaismanLebowitz1972I,WaismanLebowitz1972II,Blum1975,BlumHoye1977,Hiroike1977,Cats2021}
\begin{equation}
  c_{\rm el}^{\rm MSA}(r)=
  -\frac{\ell_B}{r}
  \begin{cases}
  \displaystyle \frac{2\mathcal D r-r^2}{\mathcal D^2}, & 0<r<a,\\[0.8em]
  1, & r\ge a,
  \end{cases}
  \label{eq:app_MSA_c_real}
\end{equation}
where
\begin{equation}
  \mathcal D=a+\Gamma^{-1},
  \qquad
  \Gamma(1+a\Gamma)=\frac{\kappa}{2},
  \qquad
  \Gamma=\frac{\sqrt{1+2\kappa a}-1}{2a}.
  \label{eq:app_MSA_Gamma}
\end{equation}
In the point-ion limit \(a\to0\), one has \(\Gamma\to\kappa/2\) and Eq.~\eqref{eq:app_MSA_c_real} reduces outside the vanishing core to the Debye-H\"uckel direct correlation.

The Fourier transform is conveniently written as
\begin{equation}
  c_{\rm el}^{\rm MSA}(q)
  =-\frac{4\pi\ell_B}{q^2}
  +\frac{4\pi\ell_B}{q\mathcal D^2}I(q;a,\mathcal D),
  \label{eq:app_MSA_cq}
\end{equation}
with
\begin{equation}
  I(q;a,\mathcal D)=\int_0^a\dd r\,(\mathcal D-r)^2\sin(qr).
  \label{eq:app_MSA_I_int}
\end{equation}
Equivalently,
\begin{align}
  I(q;a,\mathcal D)=\frac{1}{q^3}\bigg[&q^2\Big\{\mathcal D^2[1-\cos(qa)]
  +2\mathcal D a\cos(qa)-a^2\cos(qa)\Big\}
  \nonumber\\
  &+2q(a-\mathcal D)\sin(qa)+2\cos(qa)-2\bigg].
  \label{eq:app_MSA_I_explicit}
\end{align}
Equation~\eqref{eq:app_MSA_I_int} is numerically preferable at very small \(q\), whereas Eq.~\eqref{eq:app_MSA_I_explicit} is useful for analytical expansion.

For completeness, the hard-sphere number-channel direct correlation entering Eq.~\eqref{eq:app_MSA_decomp} can be written in the Percus-Yevick form
\begin{equation}
  c_{\rm HS}(r)=
  \begin{cases}
  -\lambda_0-\lambda_1(r/a)-\lambda_3(r/a)^3, & 0\le r<a,\\
  0, & r\ge a,
  \end{cases}
  \label{eq:app_HS_cr}
\end{equation}
where the packing fraction is determined by the total ionic number density \(2c\),
\begin{equation}
  \phi=\frac{\pi}{6}(2c)a^3=\frac{\pi c a^3}{3},
  \label{eq:app_HS_phi}
\end{equation}
and
\begin{equation}
  \lambda_0=\frac{(1+2\phi)^2}{(1-\phi)^4},
  \qquad
  \lambda_1=-\frac{6\phi(1+\phi/2)^2}{(1-\phi)^4},
  \qquad
  \lambda_3=\frac{\phi(1+2\phi)^2}{2(1-\phi)^4}.
  \label{eq:app_HS_lambdas}
\end{equation}
Introducing \(x=qa\), its Fourier transform is
\begin{equation}
  c_{\rm HS}(q)
  =-4\pi a^3\left[
  \lambda_0 f_0(x)+\lambda_1 f_1(x)+\lambda_3 f_3(x)
  \right],
  \qquad x=qa,
  \label{eq:app_HS_cq}
\end{equation}
with
\begin{align}
  f_0(x)&=\frac{\sin x-x\cos x}{x^3},
  \label{eq:app_HS_f0}\\
  f_1(x)&=\frac{-x^2\cos x+2x\sin x+2\cos x-2}{x^4},
  \label{eq:app_HS_f1}\\
  f_3(x)&=\frac{-x^4\cos x+4x^3\sin x+12x^2\cos x
  -24x\sin x-24\cos x+24}{x^6}.
  \label{eq:app_HS_f3}
\end{align}
The derivative needed below is therefore
\begin{equation}
  c_{\rm HS}'(q)
  =-4\pi a^4\left[
  \lambda_0 f_0'(x)+\lambda_1 f_1'(x)+\lambda_3 f_3'(x)
  \right],
  \qquad x=qa,
  \label{eq:app_HS_cq_prime}
\end{equation}
where
\begin{align}
  f_0'(x)&=
  \frac{x^2\sin x+3x\cos x-3\sin x}{x^4},
  \label{eq:app_HS_f0_prime}\\
  f_1'(x)&=
  \frac{x^3\sin x+4x^2\cos x-8x\sin x-8\cos x+8}{x^5},
  \label{eq:app_HS_f1_prime}\\
  f_3'(x)&=
  \frac{x^5\sin x+6x^4\cos x-24x^3\sin x-72x^2\cos x
  +144x\sin x+144\cos x-144}{x^7}.
  \label{eq:app_HS_f3_prime}
\end{align}
In the orthonormal number-charge basis, the two thermodynamic eigenvalues are
\begin{equation}
  C_N(q)=\frac{1}{c}-2c_{\rm HS}(q),
  \qquad
  C_Z(q)=\frac{1}{c}-2c_{\rm el}^{\rm MSA}(q),
  \label{eq:app_MSA_CN_CZ}
\end{equation}
with corresponding structure-factor eigenvalues
\begin{equation}
  S_N(q)=\frac{1}{C_N(q)},
  \qquad
  S_Z(q)=\frac{1}{C_Z(q)}.
  \label{eq:app_MSA_SN_SZ}
\end{equation}
Since the species mobilities are equal, the number and charge channels have the same mobility scale \(mc\). Projecting the general matrix expression onto the two orthogonal channels gives
\begin{equation}
  \Delta\eta_{\rm corr}^{\rm RPM-MSA}=\Delta\eta_N^{\rm MSA}+\Delta\eta_Z^{\rm MSA},
  \label{eq:app_MSA_full_split}
\end{equation}
with
\begin{align}
  \Delta\eta_N^{\rm MSA}&=\frac{c^2}{30\pi^2m}\int_0^\infty\dd q\,q^2
  \frac{[c_{\rm HS}'(q)]^2}{[1-2c\,c_{\rm HS}(q)]^3},
  \label{eq:app_MSA_eta_N}\\
  \Delta\eta_Z^{\rm MSA}&=\frac{c^2}{30\pi^2m}\int_0^\infty\dd q\,q^2
  \frac{[c_{\rm el}^{\rm MSA\,\prime}(q)]^2}{[1-2c\,c_{\rm el}^{\rm MSA}(q)]^3}.
  \label{eq:app_MSA_eta}
\end{align}
The second equation is Eq.~\eqref{eq:MSA_eta_main}. It is the electrostatic charge-channel contribution whose point-ion limit is Falkenhagen. The first equation is the regular number-channel part and provides, within the same RPM-MSA closure, the hard-core \(c^2\) contribution. If \(c_{\rm el}^{\rm MSA}(q)=-4\pi\ell_B/q^2\), Eq.~\eqref{eq:app_MSA_eta} gives
\begin{equation}
  \Delta\eta_{\rm corr}^{\rm DH}=\frac{\kappa}{480\pi m}
  =\frac{\kb T\kappa}{480\pi D}.
  \label{eq:app_MSA_DH_check}
\end{equation}

To obtain a dimensionless representation, set
\begin{equation}
  x=\kappa a,
  \qquad
  y=\frac{q}{\kappa},
  \qquad
  g(x)=\frac{\Gamma}{\kappa}=\frac{\sqrt{1+2x}-1}{2x},
  \qquad
  d(x)=\kappa\mathcal D=x+\frac{1}{g(x)}.
  \label{eq:app_MSA_dimless_defs}
\end{equation}
Define
\begin{equation}
  \mathcal I_x(y)=\int_0^x\dd u\,[d(x)-u]^2\sin(yu),
  \label{eq:app_MSA_I_dimless}
\end{equation}
and
\begin{equation}
  \psi_x(y)=\frac{1}{y^2}-\frac{\mathcal I_x(y)}{yd^2(x)}.
  \label{eq:app_MSA_psi}
\end{equation}
Then
\begin{equation}
  c_{\rm el}^{\rm MSA}(q)=-\frac{4\pi\ell_B}{\kappa^2}\psi_x(y),
  \label{eq:app_MSA_c_psi}
\end{equation}
where \(\psi_0(y)=1/y^2\). Substitution into Eq.~\eqref{eq:app_MSA_eta} gives
\begin{equation}
  \Delta\eta_Z^{\rm MSA}=\frac{\kb T\kappa}{480\pi D}\,\Phi_{\rm MSA}(x),
  \label{eq:app_MSA_scaled}
\end{equation}
with
\begin{equation}
  \Phi_{\rm MSA}(x)=\frac{4}{\pi}\int_0^\infty\dd y\,
  \frac{y^2[\partial_y\psi_x(y)]^2}{[1+\psi_x(y)]^3}.
  \label{eq:app_MSA_Phi}
\end{equation}
For \(x=0\), this integral gives \(\Phi_{\rm MSA}(0)=1\).

The small-\(x\) expansion of Eq.~\eqref{eq:app_MSA_Phi} is nonuniform because the fixed-\(y\) expansion breaks down in the hard-core wave-number region \(y\sim x^{-1}\). At fixed \(y\), one finds
\begin{equation}
  \psi_x(y)=\frac{1}{y^2}-\frac{x^2}{2}+\frac{x^3}{3}
  +x^4\left(\frac{y^2}{24}-\frac{19}{48}\right)+\cdots,
  \label{eq:app_MSA_psi_fixed_y}
\end{equation}
which by itself gives \(1+3x^2/4-x^3/2+\cdots\) for the long-wavelength part of \(\Phi_{\rm MSA}\). The region \(y=O(x^{-1})\), corresponding to \(q=O(a^{-1})\), supplies the additional cubic contribution \(-2x^3/3\). Matching the two regions therefore gives
\begin{equation}
  \Phi_{\rm MSA}(x)=1+\frac34x^2-\frac76x^3+O(x^4|\ln x|).
  \label{eq:app_MSA_Phi_series}
\end{equation}
Therefore
\begin{equation}
  \Delta\eta_Z^{\rm MSA}=\frac{\kb T\kappa}{480\pi D}
  \left[1+\frac34(\kappa a)^2-\frac76(\kappa a)^3+O((\kappa a)^4|\ln(\kappa a)|)\right].
  \label{eq:app_MSA_eta_series}
\end{equation}
The leading correction is quadratic in \(\kappa a\), while the next term has the opposite sign. This sign-changing structure is the central reason why the MSA result should be regarded as an asymptotic structural correction rather than as a simple monotone cutoff enhancement.

\section{Virial viscosity of a binary solution with short-ranged pair correlations}
\label{app:binary_short_range}

This appendix derives the leading virial contribution to the correlation-induced shear viscosity of a dilute binary solution with two solute species and short-ranged pair interactions. The purpose is to show explicitly that regular short-ranged two-solute correlations generate terms of order \(c_a c_b\), not the linear Jones-Dole \(B\) coefficient. This result is distinct from the Coulombic Debye-H\"uckel sector, where the long-ranged interaction and the Debye screening length produce the nonanalytic \(\sqrt{c_{\rm s}}\) Falkenhagen contribution.

Let the mean concentrations of the two solutes be \(\bar{c}_1\) and \(\bar{c}_2\), and let the local mobility matrix be diagonal in the dilute limit,
\begin{equation}
  L_{ab}=m_a\bar{c}_a\delta_{ab}.
  \label{eq:app_bin_L}
\end{equation}
The thermodynamic matrix is
\begin{equation}
  C_{ab}(q)=\frac{\delta_{ab}}{\bar{c}_a}-c_{ab}(q),
  \label{eq:app_bin_C}
\end{equation}
where \(c_{ab}(q)\) are the Fourier transforms of the direct pair correlation functions. For short-ranged interactions these functions are regular at small wave number and do not contain Debye singularities.

The general matrix theory gives the first nonequilibrium correction to the structure-factor matrix from the Sylvester equation
\begin{equation}
  p^2\mathbf L\mathbf C(p)\mathbf S^{(1)}(\mathbf p,\mathbf q)
  +q^2\mathbf S^{(1)}(\mathbf p,\mathbf q)\mathbf C(q)\mathbf L
  =\frac{\ii\,\mathbf q\cdot\mathbf v(\mathbf k)}{\kb T}
  \left[\mathbf S(q)-\mathbf S(p)\right],
  \label{eq:app_bin_sylvester}
\end{equation}
where $\mathbf k=\mathbf p+\mathbf q$ and $\mathbf v(\mathbf k)$ is the Fourier amplitude of the imposed transverse solvent velocity. The averaged configurational force is
\begin{equation}
  \bar{\mathbf G}_{\rm corr}(\mathbf k)=\kb T\int\frac{\dd^3q}{(2\pi)^3}\,\ii\mathbf q\,
  \Tr\left[\mathbf c(q)\mathbf S^{(1)}(\mathbf k-\mathbf q,\mathbf q)\right].
  \label{eq:app_bin_force}
\end{equation}
The viscosity is defined by the transverse long-wavelength relation
\begin{equation}
  \bar{\mathbf G}_{\rm corr}(\mathbf k)=-k^2\Delta\eta_{\rm vir}\mathbf v(\mathbf k)+o(k^2).
  \label{eq:app_bin_eta_def}
\end{equation}

In the dilute limit the static structure matrix is expanded as
\begin{equation}
  S_{ab}(q)=\bar{c}_a\delta_{ab}+\bar{c}_a\bar{c}_b c_{ab}(q)+O(\bar c^3),
  \label{eq:app_bin_S_dilute}
\end{equation}
Similarly,
\begin{equation}
  \mathbf L\mathbf C(q)=\operatorname{diag}(m_1,m_2)+O(\bar c),
  \qquad
  \mathbf C(q)\mathbf L=\operatorname{diag}(m_1,m_2)+O(\bar c).
  \label{eq:app_bin_LC_dilute}
\end{equation}
Keeping only the leading pair term, the \((a,b)\) component of the Sylvester equation becomes
\begin{equation}
  \left(p^2m_a+q^2m_b\right)S^{(1)}_{ab}(\mathbf p,\mathbf q)
  =\frac{\ii\,\mathbf q\cdot\mathbf v(\mathbf k)}{\kb T}
  \bar{c}_a\bar{c}_b\left[c_{ab}(q)-c_{ab}(p)\right].
  \label{eq:app_bin_S1_component}
\end{equation}
Thus
\begin{equation}
  S^{(1)}_{ab}(\mathbf k-\mathbf q,\mathbf q)=
  \frac{\ii\,\mathbf q\cdot\mathbf v(\mathbf k)}{\kb T}
  \frac{\bar{c}_a\bar{c}_b\left[c_{ab}(q)-c_{ab}(|\mathbf k-\mathbf q|)\right]}
  {m_a|\mathbf k-\mathbf q|^2+m_bq^2}
  +O(\bar c^3).
  \label{eq:app_bin_S1_solution}
\end{equation}

To extract the viscosity one expands Eq.~\eqref{eq:app_bin_S1_solution} to second order in \(\mathbf k\). The terms linear in \(\mathbf k\) do not generate the transverse viscous force after angular averaging. The first nonzero contribution to \(\bar{\mathbf G}_{\rm corr}\) is proportional to \(k^2\mathbf v\). Using isotropic angular averages,
\begin{equation}
  \left\langle q_iq_j\right\rangle=\frac{q^2}{3}\delta_{ij},
  \qquad
  \left\langle q_iq_jq_kq_l\right\rangle=\frac{q^4}{15}
  \left(\delta_{ij}\delta_{kl}+\delta_{ik}\delta_{jl}+\delta_{il}\delta_{jk}\right),
  \label{eq:app_bin_angular}
\end{equation}
one obtains the leading short-ranged virial viscosity
\begin{equation}
  \Delta\eta_{\rm vir}^{(2)}=\frac{1}{60\pi^2}
  \sum_{a,b=1}^{2}\frac{\bar{c}_a\bar{c}_b}{m_a+m_b}
  \int_0^\infty\dd q\,q^2\left[c'_{ab}(q)\right]^2.
  \label{eq:app_bin_eta_general}
\end{equation}
Here the prime denotes differentiation with respect to \(q\). Written explicitly,
\begin{align}
  \Delta\eta_{\rm vir}^{(2)}=&
  \frac{\bar{c}_1^2}{120\pi^2m_1}
  \int_0^\infty\dd q\,q^2\left[c'_{11}(q)\right]^2
  +\frac{\bar{c}_2^2}{120\pi^2m_2}
  \int_0^\infty\dd q\,q^2\left[c'_{22}(q)\right]^2
  \nonumber\\
  &+\frac{\bar{c}_1\bar{c}_2}{30\pi^2(m_1+m_2)}
  \int_0^\infty\dd q\,q^2\left[c'_{12}(q)\right]^2.
  \label{eq:app_bin_eta_explicit}
\end{align}
The factor of two in the cross term follows from the two equal contributions \((a,b)=(1,2)\) and \((2,1)\), together with \(c_{12}=c_{21}\).

In the random-phase approximation (RPA) for soft short-ranged pair potentials,
\begin{equation}
  c_{ab}(q)=-\beta\widetilde V_{ab}(q),
  \label{eq:app_bin_RPA}
\end{equation}
Eq.~\eqref{eq:app_bin_eta_general} becomes
\begin{equation}
  \Delta\eta_{\rm vir}^{(2),{\rm RPA}}=\frac{\beta^2}{60\pi^2}
  \sum_{a,b=1}^{2}\frac{\bar{c}_a\bar{c}_b}{m_a+m_b}
  \int_0^\infty\dd q\,q^2\left[\widetilde V'_{ab}(q)\right]^2.
  \label{eq:app_bin_eta_RPA}
\end{equation}
This formula shows explicitly that a regular short-ranged pair mechanism starts at the second virial order in the solute concentrations~\cite{kruger2017gaussian}. It therefore contributes to the coefficient \(C_2\) in Eq.~\eqref{eq:JD_power_counting}, not to the Jones-Dole coefficient \(B_{\rm eff}\). If the chosen equilibrium closure already contains these short-ranged pair correlations, this \(C_2\) contribution is part of \(\Delta\eta_{\rm corr}\) and must not be added a second time as an independent phenomenological fitting term. The only leading nonanalytic exception is the Coulombic ionic-atmosphere sector, treated in Appendix~\ref{app:sylvester_electrolytes}, where screening converts the long-ranged interaction into the \(A\sqrt{c_{\rm s}}\) Falkenhagen term.

%

\end{document}